\documentclass[sigconf,nonacm]{acmart}
\AtBeginDocument{%
  }

\acmConference[arXiv '26]{arxiv.org}{\today}{Online Distribution}

\usepackage{graphicx} 
\usepackage{todonotes} 
\usepackage{subcaption}
\usepackage{hyperref} 
\usepackage{cleveref} 
\usepackage{url}

\title{Evolve: An Agentic Framework for Cache Optimization}

\author{Yaniv Holder}
\email{yaniv.holder@gmail.com}
\affiliation{%
  \institution{Technion - Israel Institute of Technology}
  \city{Haifa}
  \country{Israel}
}

\author{Dvir David Biton}
\email{dbiton@campus.technion.ac.il}
\affiliation{%
  \institution{Technion - Israel Institute of Technology}
  \city{Haifa}
  \country{Israel}}

\author{Roy Friedman}
\email{roy@cs.technion.ac.il}
\affiliation{
  \institution{Technion - Israel Institute of Technology}
  \city{Haifa}
  \country{Israel}
}

\date{\today}

\begin{document}

\begin{abstract}
The diversity of workloads, performance metrics, and potential system optimizations makes designing an optimal caching middleware a daunting task.
For example, cache replacement policies can exhibit widely varying hit ratios depending on workload characteristics and cache sizes.
Moreover, the choice of cache replacement policy may impact the computational complexity and meta-data size required for cache management, which may also be impacted by the internal cache organization (e.g., fully associative vs. k-way) and supporting data structures.
Consequently, state-of-the-art caching libraries are still hand-crafted by experts and carefully tuned to narrow workload classes and design goals.
Adapting a cache to a new setting, or improving it as a robust general-purpose solution, still requires a labor-intensive redesign process that does not scale to the diversity of modern workloads and deployment constraints.

We present \emph{Evolve}, an agentic framework for automatically improving caching middleware implementations.
Starting from an existing design, Evolve searches for superior variants under a set of target workloads.
Each cycle proposes a cohort of LLM-implemented variants, validates them through deterministic correctness gates, scores survivors on a multi-dimensional plugin-based fitness vector.
The framework also stores LLM-generated insights in a knowledge ledger that supports cross-cycle learning and guides future exploration.
As a case study, we apply Evolve on a few different cache implementations with different models, and evaluate the variants it produces along the targeted score functions.
\end{abstract}

\maketitle


\section{Introduction}


Caching middleware is commonly employed in systems where requests exhibit a non-negligible degree of locality and are therefore likely to recur.
By retaining previously retrieved responses, the cache can reduce user-perceived latency while simultaneously lowering communication and computation overheads. 
As a result, caching improves both the scalability and the reliability of the underlying service infrastructure.

In many systems, cache capacity is limited, necessitating the use of a \emph{cache management policy} to determine which items should be admitted into the cache and which existing items should be evicted when space is needed.
Because future accesses are unknown, these decisions must be based solely on observations of past behavior and predictions of future utility.
The wide diversity of workload characteristics makes it difficult for any single approach to perform well universally. 
Consequently, a rich body of research has emerged, spanning policies tailored to specific access patterns as well as adaptive and learning-based techniques that seek to adjust automatically to changing workloads~\cite{LRU,WebCacheSurvey,WLFU,2Q,LRUK,LFUDA,LFRU,GD,GDSF,SIEVE,ARC,wTinyLFU,car,FRD,Hyperbolic,AdaptSize,LIRS,DLIRS,LHD,LRB,LeCar,ALPS,HALP,GL-Cache,MAT,Baleen,OmniCache,HR-Cache}.

Because a cache is intended to improve system performance, the overheads associated with managing it must also be carefully considered. 
In addition to cache effectiveness, factors such as computational cost, metadata footprint, and bookkeeping complexity can have a significant impact on overall efficiency. 
Consequently, the cache's internal organization, lookup latency, and the data structures required to support the management policy should all be taken into account when evaluating or designing a caching solution.

Traditionally, identifying a cache design that achieves a desired tradeoff among hit ratio, computational overhead, metadata footprint, and implementation complexity has required substantial manual effort and expert knowledge. 
The process of tuning cache parameters, selecting appropriate management policies, and evaluating alternative designs is often time-consuming and labor-intensive. 
In this work, we seek to automate this process through Evolve, an agentic framework that incrementally improves and optimizes cache designs for specific objectives and representative workloads.

\begin{figure*}
    \centering
    \includegraphics[width=0.92\linewidth]{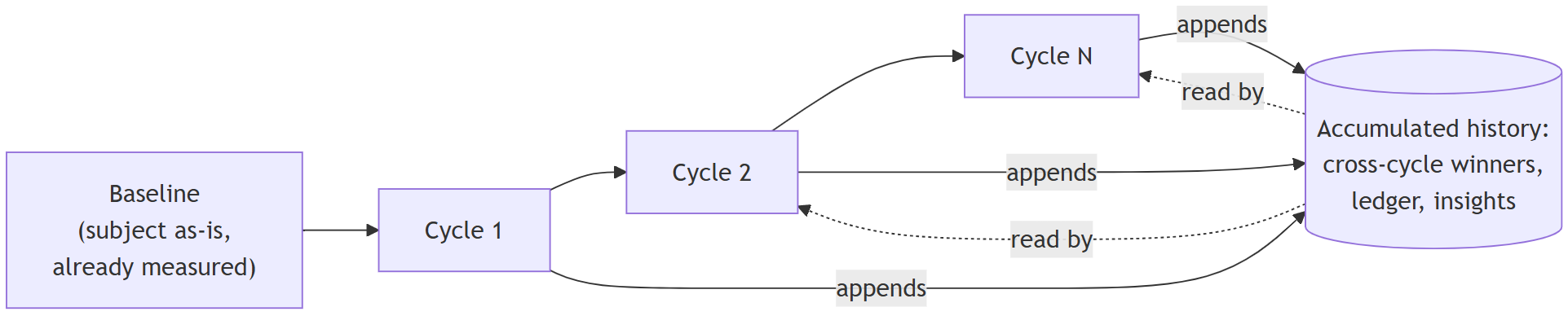}
    \caption{Evolve's Main Loop}
    \label{fig:evolve-loop}
\end{figure*}

\begin{figure}
    \centering
    \includegraphics[width=\linewidth]{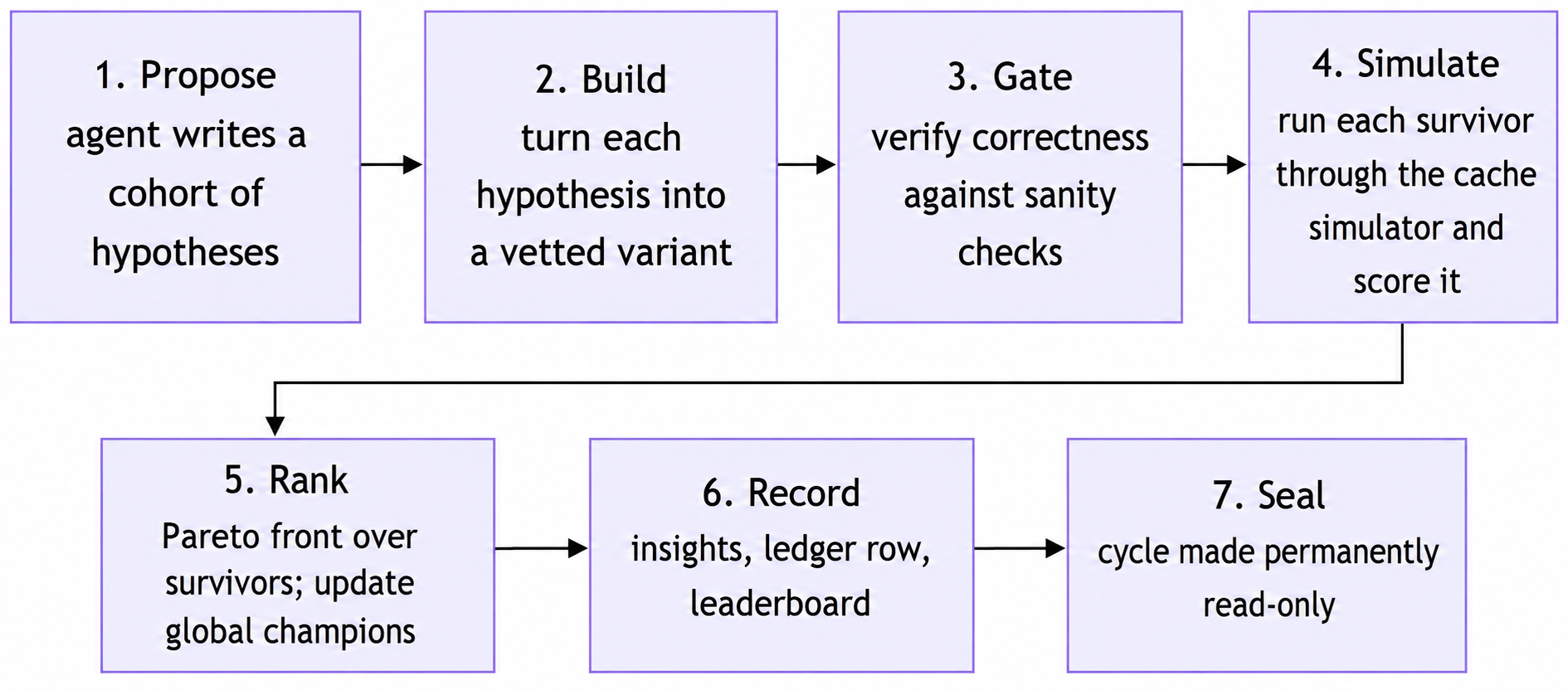}
    \caption{The Steps of an Evolve's Cycle}
    \label{fig:evolve-iteration}
\end{figure}

Starting from a baseline implementation, Evolve executes an iterative refinement loop in which it continuously explores and evaluates design alternatives, as illustrated in Figure~\ref{fig:evolve-loop}. 
During each cycle (or iteration), Evolve analyzes the current state of the search along with the insights accumulated from previous experiments, formulates hypotheses for potential improvements, generates the corresponding code modifications, compiles the resulting variants, and evaluates them using a suite of performance benchmarks, as illustrated in Figure~\ref{fig:evolve-iteration}.
To ensure correctness, Evolve is provided with a set of sanity checks that verify that generated implementations satisfy the expected cache semantics.

At the end of each cycle, Evolve analyzes the experimental results and extracts insights regarding the effectiveness of the explored design choices. 
These insights are used to identify promising directions, and guide subsequent rounds of optimization. 
Through this closed-loop process, Evolve progressively discovers cache designs that better satisfy the desired performance objectives.
We emphasize that each LLM assisted phase of each cycle is executed through a dedicated agent owning its specific context and capabilities.

The target design tradeoff is specified by providing Evolve with a pluggable collection of performance metrics together with their relative weights, thereby defining the optimization objective. 
Equally important is the choice of training workloads, which largely determines the direction of the search process.
Training on a small set of highly homogeneous workloads steers Evolve toward more specialized designs that are finely tuned to those particular access patterns.
Conversely, a diverse set of workloads encourages Evolve to discover more generic and adaptable solutions.

Importantly, Evolve does not merely recommend design choices or parameter settings. 
Rather, its output is a complete, executable cache implementation that can be deployed and used directly. 
As a result, the framework automates the entire optimization pipeline, from design-space exploration and evaluation to the generation of production-ready cache code.

Evolve provides several mechanisms for controlling both optimization cost and execution time. 
For example, users may specify a total tokens budget, limit the maximum number of refinement cycles, and control the number of hypotheses generated and evaluated per cycle. 
These parameters allow tailoring the search process to the available computational resources and desired turnaround~time.

Evolve enables users to constrain the types of modifications that may be applied to the baseline implementation. 
Restricting the search space can substantially reduce exploration costs and accelerate convergence, whereas greater freedom allows investigating a broader range of architectural and algorithmic alternatives. 

Evolve maintains a detailed ``trail of thought'' throughout its execution, providing transparency into the decisions that led to the final design.
Operators can inspect the hypotheses explored during each cycle, review generated code variants, and examine the corresponding evaluation results. 
In addition, Evolve records the insights and observations derived from its experiments, enabling users to better understand the explored design space, validate the reasoning behind specific design choices, and learn from both successful and unsuccessful optimization attempts.
In fact, we also record every agent's full context including tools used and internal~thoughts.

Finally, Evolve's design is generic, extensible, and independent of any particular toolchain or AI model. 
Its modular architecture enables Evolve to balance cost, performance, and accuracy, while facilitating the integration of future tools and models.

To evaluate Evolve and demonstrate the flexibility of its optimization process, we experimented with five distinct baseline cache implementations: a naïve LRU cache~\cite{LRU}, TinyLFU~\cite{wTinyLFU}, S3-FIFO~\cite{S3FIFO}, a set-associative cache and a novel Dash~\cite{Dash}-inspired cache.
The latter two support classic LRU, timestamp LRU, LFU, FIFO, and a novel zero-metadata LFUDA~\cite{LFUDA} approximation nicknamed Swap.
These baselines span a range of design complexities.

Across all evaluated configurations, Evolve successfully produced cache implementations that outperformed the baseline subjects from which the optimization process began. 
We also observed a relationship between model sophistication and optimization quality: more capable language models achieved larger performance improvements. 
While the exact gains varied across workloads and baseline architectures, this suggests that advances in language-model reasoning capabilities can directly translate into improved design-space exploration and optimization outcomes.

We have also witnessed that the hypothesis-generation agent continuously proposed refinements even for non-winning hypotheses and corresponding variants from previous cycles. 
This indicates that the agent was able to recognize potentially promising design directions even when their current instantiations did not achieve the best measured performance. 
Such behavior is particularly valuable for avoiding local optimum.
In effect, the agent demonstrated an ability to distinguish between a weak implementation of an idea and a fundamentally unpromising direction.

Finally, we observed that the agent is well versed in the cache-management literature.
The agent frequently combined ideas originating from different policies, adapted them to the current cache architecture, and occasionally proposed extensions that went beyond their original formulations. 
This highlights the potential of agentic optimization frameworks to leverage existing domain knowledge while simultaneously exploring novel combinations and refinements that may not have been previously considered.

\label{sec:prelim}

\section{Caching Basics}
\label{sec:prelim}


In this work, we focus on software-managed caches of the kind commonly used in storage systems and distributed middleware services. 
Such caches are expected to support at least the following two operations:

\begin{description}
\item[Update($k,v$):] Insert a new object identified by $k$ with value $v$, or update the value of an existing cached object with the same identifier.
\item[Get($k$):] Return the most recently stored value $v$ associated with identifier $k$, or $\bot$ if the object is not currently stored in the cache.
\end{description}

A cache is not required to store every object presented to it and may choose to reject requests to admit current non-cached items. 
However, if an object is already present in the cache, an \texttt{Update} operation must update its stored value accordingly.
A \texttt{Get} operation that finds the requested object in the cache is referred to as a \emph{cache hit}; otherwise, it is a \emph{cache miss}.

To determine which objects should reside in the cache, a cache may employ both an \emph{admission policy} and an \emph{eviction policy}. 
The admission policy decides whether a newly encountered object should be stored, while the eviction policy determines which existing object should be removed when space must be reclaimed. 
Together, these policies constitute the cache's \emph{management policy} and largely determine its effectiveness under a given workload.

The fraction of cache accesses that result in a hit out of the total number of accesses observed up to a given point is referred to as the \emph{hit ratio}. 
Since cache hits avoid accessing the underlying storage or service, the primary objective of a cache management policy is typically to maximize this metric.

In addition to achieving a high hit ratio, a cache must maintain efficient data structures that support fast lookup, insertion, update, and removal operations. The memory consumed by these auxiliary data structures is commonly referred to as the cache's \emph{metadata}. 
Both the size of this metadata and the computational overhead associated with maintaining it can significantly affect the overall efficiency of the cache and therefore constitute important considerations in cache design.





\section{Evolve}
\label{sec:evolve}

The Evolve architecture is an evolutionary, agent-driven optimization framework designed to autonomously design, implement, and validate caching middleware. 
Evolve treats cache design as a textual search problem, utilizing an LLM for any judgmental point such as iteratively propose code mutations tailored for a specific set of workloads.
The workload should be representative of the target environment, allowing the cache to be tailored for its intended use case. 
The entire cache is generated as a data structure, allowing greater flexibility and optimizations compared to only targeting the cache management policy.

Generated variants of the cache must pass correctness gates before being empirically benchmarked against simulated trace workloads. 
Evolve evaluates variants across multiple metrics such as hit rate, throughput, and metadata overhead to maintain a front of globally best performing solutions. 
This evolutionary process is recorded in an append-only Knowledge Ledger, providing a "trail of thought" for its optimization process.
The ledger captures the agent's historical insights and performance metrics to systematically guide future cycles and prevent the repetition of past mistakes, as well as for external auditing~purposes.

\subsection{Architectural Overview}
\label{subsec:architecture}

The overarching search process in the Evolve framework is formalized as a \emph{run}.
A run constitutes the complete optimization loop, initialized from a strictly evaluated baseline cache architecture, as illustrated in Figure~\ref{fig:evolve-loop}.
Each iteration of the loop is referred to as a \emph{cycle}.
Each cycle is composed of multiple steps, as shown in Figure~\ref{fig:evolve-iteration}.
A summary of Evolve's main concepts appears in Table~\ref{tbl:main-concepts}.

Intuitively, the cycle's goal is to start from some baseline cache(s), propose potential improvements, evaluate them against designated performance metrics, and then identify \emph{winners} and generate \emph{insights} that could potentially help future cycles.
We refer to each baseline cache as a \emph{subject} of optimization.
The subject is an entire cache, implementing a standardized cache interface. 
It is encapsulated as a self contained Rust crate paired with a manifest file. 
Hence, to ensure the search trajectory is cumulative rather than a sequence of isolated experiments, the run continuously propagates state across cycles.
This state includes all subjects considered in all previous cycles, the insights gained, and the identified winners.

We note that the propose, build, and insights generation both during the record phase of each cycle as well as globally across cycles, are handled through agents.
Each of these agents is independent of the others, running with its own private context.
All other aspects of the framework are executed as deterministic code.

\begin{table}[tp]
\centering
\begin{tabular}{p{0.18\linewidth} p{0.74\linewidth}}
\toprule
\textbf{Concept} & \textbf{Description
} \\
\midrule

\emph{Run} &
A complete execution of the Evolve optimization process, starting from one or more baseline cache implementations and consisting of multiple optimization cycles. \\

\emph{Cycle} &
A single iteration of the optimization loop, comprising the propose, build, gate, simulate, rank, record, and seal phases. \\

\emph{Subject} &
A baseline cache implementation that serves as an optimization target. A subject is packaged as a self-contained Rust crate implementing the standardized cache interface. \\

\emph{Winners} &
A cache variant that achieves top performance according to the pluggable performance metrics (optimization objectives) factored according to their weights vector. Winners are tracked both per-cycle and globally across a run. \\

\emph{Insight} &
Knowledge extracted from previous evaluations regarding effective and ineffective design choices. Insights help guide future exploration. \\

\emph{Cohort} &
The collection of hypotheses generated and evaluated during a single optimization cycle. \\

\emph{Hypothesis} &
A conceptual proposal describing a potential improvement to one or more subjects. Hypotheses are transformed into executable cache variants during the build phase. \\

\emph{Variant} &
A concrete cache implementation generated from a hypothesis. Variants are compiled, validated, simulated, and ranked during each cycle. \\

\emph{Extension Point} &
A designated code region that may be modified by the agent. Extension points can be used to focus the search space. \\

\emph{Gate} &
A deterministic validation step that verifies properties such as successful compilation, interface compliance, and semantic correctness before a variant can be evaluated. \\

\emph{Self-Repair} &
A recovery mechanism triggered when a variant fails a gate. The agent is provided with failure diagnostics and given a bounded number of opportunities to correct the implementation. \\

\emph{Fitness Vector} &
A multi-dimensional representation of a variant's performance across pluggable metrics such as hit ratio, execution cost, and metadata overhead. \\

\bottomrule
\end{tabular}
\caption{Core concepts in the Evolve framework.}
\label{tbl:main-concepts}
\end{table}

\subsubsection{Propose Phase}
During the first phase of each cycle, the propose phase, the generative agent defines a \emph{Cohort} consisting of multiple \emph{hypotheses}, each representing a distinct conceptual approach for improving the baseline(s) cache(s) of that cycle.

\subsubsection{Build Phase}
During the second phase, the build phase, each hypothesis is implemented as a \emph{variant}, which is the concrete code realization of this hypothesis. 
To preserve the integrity of the original subject crate, variants are implemented strictly as code overlays rather than direct mutations of the source~repository.

The agent's ability to mutate code is confined to \emph{extension points}, which are explicitly declared code seams (such as eviction policies or bucket implementations, in the case of set-associative cache designs).
Protected files, such as the JNI boundary (when interacting with a Java-based cache simulator like Caffeine~\cite{CaffeineProject}), enforce invariants and cannot be altered by the agent. 
The reason for the above is to enable focusing the LLM's search process, which reduces the convergence time and conserves token consumption, as well as protecting the environment from rogue agent's behavior.
We note that this does not impose any limitation on the framework's abilities, since it is always possible to enable all extension points with no invariants, allowing complete freedom for the LLM.

\subsubsection{Gate Phase}
In the gate phase, each generated variant must pass deterministic \emph{gates}, which minimally include a Build gate, a Contract gate, and a Universal invariant gate.
If a gate rejects a variant, the framework triggers a \emph{self-repair} protocol, re-prompting the agent with the precise failure trace.
These help ensure that the variant at least compiles, and implements correct caching semantics.
If the agent exhausts its bounded attempt budget without producing a compliant variant, the variant is rejected and dropped from the cohort.
The choice of gates to be used is controllable, and additional gates can be added to the ones provided by default.

\subsubsection{Simulate Phase}
In the simulate phase, variants that survive the correctness gates are executed inside a cache simulator.
Evolve utilizes a subject-agnostic simulator interface, leveraging the high-performance Caffeine Java simulator~\cite{CaffeineProject}.
The variant's compiled Rust library interacts with the Java-based simulator over pointer-based JNI to process empirical access traces. 

\subsubsection{Rank Phase}
The results of the simulation are fed into the rank phase.
In this phase, fitness plugins translate raw operational metrics into discrete performance dimensions (such as hit rate, per-operation time, and metadata overhead).
These dimensions are subsequently aggregated into a comprehensive \emph{fitness vector}, which is used to rank the variants and identify the \emph{round winners}.

The system identifies the cycle winners and continuously updates the global winners across all historical cycles.

\subsubsection{Record Phase}
The framework enforces an append-only Ledger architecture.
During the record phase, the cycle's variants hypothesis, code, insights, cycle summaries, and historical telemetry are appended to the ledger as immutable artifacts, such as \texttt{cycles\-ledger.jsonl} and \texttt{leaderboard.md}, guaranteeing an auditable dataset that contextually guides future search cycles.

\subsubsection{Seal Phase}
As a safety guard, as a final act, the seal phase sets all data related to the current cycle as read-only.
This guarantees an immutable, reproducible, and auditable trail of the search~history.

\begin{figure}
    \centering
    \includegraphics[width=\linewidth]{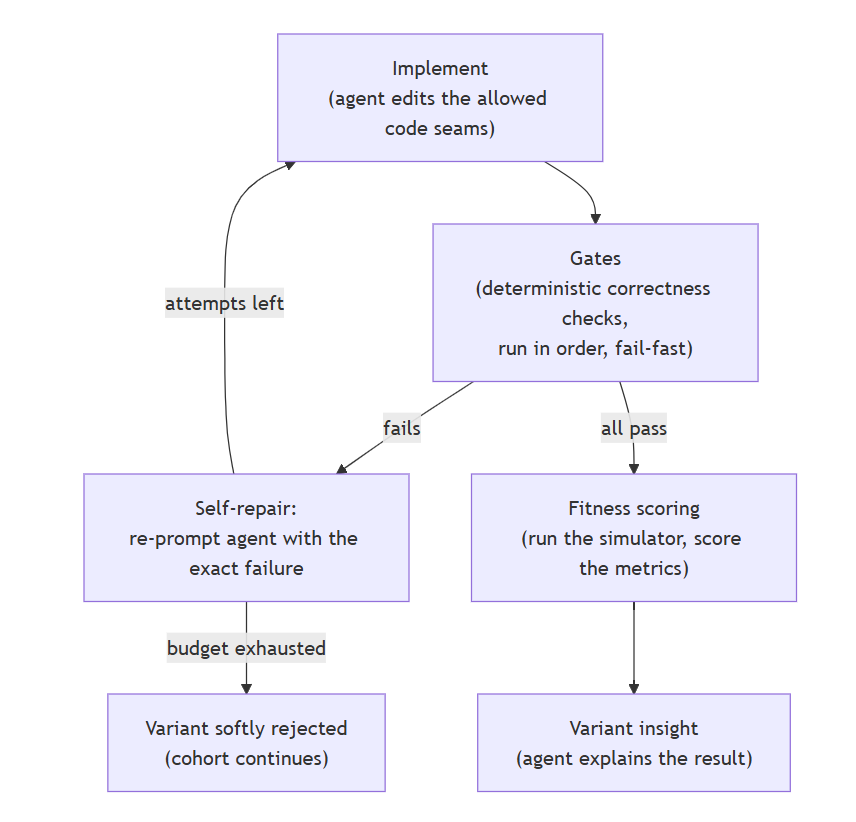}
    \caption{Evolve's variant pipeline architecture}
    \label{fig:variant-pipeline}
\end{figure}

\subsubsection{The Per-Variant Pipeline}
Figure~\ref{fig:variant-pipeline} illustrates the above phases from the point of view of a single variant.
After the LLM generates an implementation, it is passed to the gates phase to verify that it passes basic sanity checks.
If it passes these checks, it is then simulated, scored, and the respective insights are derived for it.
Otherwise, it goes through a self-repair, giving the LLM a chance to fix the code.
If this variant's self-repair budget is exhausted before it successfully passes the gate tests, then it gets~discarded.

\subsection{Implementation}
\label{subsec:implementation}

We implemented the Evolve framework as an open-source toolchain, publicly available online~\cite{GitHub}. 
The framework is partitioned across four primary technological domains.

\subsubsection{Orchestration and Agent Management}
The overarching evolutionary loop, encompassing hypothesis generation, self-repair routing, evaluation dispatch, and variants ranking is implemented in Python. 
This orchestration layer interfaces directly with the underlying LLM APIs and manages the file-system state. 
To preserve the integrity of the baseline source code, the framework utilizes an overlay system. 
When the agent generates a code modification (a variant), the Python orchestrator writes the changes as isolated file overlays targeting explicitly declared extension points, rather than destructively mutating the subject repository.

\subsubsection{Subject Caches and Code Generation}
The target cache implementations (subjects) are written in Rust. 
Rust was selected as the target language because its strict compiler and memory safety guarantees act as an effective first-line filter for LLM-generated code. 
Trivial algorithmic mistakes or memory leaks are frequently caught immediately during the framework's Build gate. 
Each variant is compiled independently in release mode into a native shared library, ensuring that performance benchmarks reflect highly optimized machine code.

\subsubsection{Simulation and Native Bridging}
To evaluate variants against industry-standard workloads without reinventing trace-replay infrastructure, Evolve integrates with the high-performance Caffeine Java simulator~\cite{CaffeineProject}. 
We developed an efficient bridging mechanism utilizing pointer-based Java Native Interface (JNI). 
During the simulation phase, a lightweight Java wrapper class loads the variant's compiled shared library. 
The Rust implementation returns an opaque pointer upon initialization, and all subsequent cache operations are routed across the JNI boundary with minimal overhead.
This allows Evolve to exploit Caffeine's mature simulation engine while profiling the native performance characteristics of the generated Rust cache.

\subsubsection{Configuration and Extensibility}
Evolve is inherently subject-agnostic. 
Every cache subject is encapsulated within its own isolated crate alongside a declarative file. 
This manifest defines the subject's identity, allowable extension points, protected files (such as the JNI boundary), simulator wiring, and the specific fitness plugins to be executed, such as the hit-rate, memory usage and total runtime. 
This decentralized configuration allows introducing entirely new cache architectures or evaluation metrics into the framework without modifying the core evolutionary loop.

\subsection{Outputs}
We encourage the reader to explore our repository~\cite{GitHub} for a more complete picture.
Of particular interest is the \texttt{outputs} directory, which include the outputs of several runs, named after the subject cache they were optimizing, the model used, and the date and time the run took place.
Here, the \texttt{cross-cycle-insights.md} file summarizes the global insights gained by the LLM, such as recurring wins, recurring failures, open question, and per-policy notes.
The \texttt{leaderboard.md} summarizes the performance metrics recorded during each cycle and for each variant of that cycle, as exemplified in Table~\ref{tbl:leaderboard}, which summarizes some particular run.

\begin{table}[]
    \centering
    \begin{tabular}{|c|c|c|}
    \hline
       \textbf{cycle} & \textbf{variants} & \textbf{hit-rate} \\ \hline
       baseline & baseline & 0.661 \\ \hline
       001  &  v001, v002, v003 & 0.723, 0.661, 0.689 \\ \hline
       002  &  v001, v002, v003 & 0.741, 0.723, 0.661 \\ \hline
       003  &  v001, v002, v003 & 0.712, 0.705, 0.742 \\ \hline
       004  &  v001, v002, v003 & 0.689, 0.689, 0.661 \\ \hline
       005  &  v001, v002, v003 & 0.742, 0.689, 0.744 \\ \hline
       006  &  v001 (winner), v002, v003 & 0.765, 0.731, 0.744 \\ \hline
    \end{tabular}
    \vspace{1em}
    \caption{A sample \texttt{leaderboard.md} file. In this run, variant v001 of cycle 006 is the winner, improving the hit-ratio for the given trace from 66\% obtained by the baseline (a set-associative LRU cache) to over 76\%. We can see that variants of advanced cycles sometimes yield worse hit-ratio than variants of earlier cycles.}
    \label{tbl:leaderboard}
\end{table}

The subdirectory \texttt{cycles} include the numbered cycles outputs, each divided into a \texttt{hypotheses} subdirectory, a \texttt{variants} subdirectory, a cycle insights file and additional per cycle data.
The \texttt{hypotheses} subdirectory include the cycles' hypotheses, while the \texttt{variants} subdirectory includes the actual code as well as the results and insights specific to this variant and its execution.
As can be seen there, each hypothesis specifies to which parent variant it refers to, a high level description of what it is trying to do, the rationale for its~choices, and the changes needed w.r.t. to its parent.

%
%

\section{Sample Subject Caches}
\label{sec:starting-caches}

As discussed earlier, one of Evolve's inputs is a baseline cache implementation that serves as the starting point, or subject, for the optimization process. 
Evolve defines a standard cache interface, making it straightforward to incorporate arbitrary cache implementations into the framework. 

\subsection{Fully-Associative LRU}
Fully associative organizations are among the most common designs for software-managed caches, and LRU~\cite{LRU} remains one of the most widely used cache management policies due to its simplicity and intuitive appeal, despite often being outperformed by more advanced alternatives. 
Consequently, a fully associative LRU cache provides a natural baseline for evaluating Evolve.

Our implementation consists of a hash table that maps object identifiers to cached entries, enabling constant-time lookups, and a doubly linked list that maintains objects in recency order. 
Newly inserted items are placed at the head of the list, and every cache hit causes the corresponding entry to be removed from its current position and moved to the head, reflecting its recent access. 
When the cache reaches capacity and an eviction is required, the item at the tail of the list, corresponding to the LRU entry, is~removed. 

\subsection{S3-FIFO}
S3-FIFO~\cite{S3FIFO} is a recent, state-of-the-art policy that achieves high scalability and scan-resistance by organizing the cache into three distinct FIFO queues (a small window, a main cache, and a ghost cache). 
Because items are inserted and evicted in strict FIFO order, the policy requires minimal metadata updates upon cache hits, drastically reducing lock contention. 
This makes it an important baseline for evaluating highly concurrent, throughput-constrained workloads, such as multi-tenant cloud storage.

\subsection{TinyLFU}
W-TinyLFU (Window TinyLFU)~\cite{wTinyLFU} is a state-of-the-art caching policy that integrates a traditional eviction strategy with a highly space-efficient, frequency-based admission control mechanism. The architecture is partitioned into a small recency-based window cache designed to absorb bursty, short-term access patterns, and a larger main cache typically managed by Segmented LRU (SLRU). 

The core innovation of W-TinyLFU lies in its admission gate between the window and main cache. 
When an item is evicted from the window, the policy utilizes a Count-Min Sketch, a compact, approximate frequency counting structure, to compare the historical frequency of the incoming item against the item currently scheduled for eviction from the main cache. 
This sketch-driven admission process effectively filters out sparse, transient requests while retaining highly reused items, making it an exceptionally strong baseline for environments with heavy-tailed popularity distributions.
Also, W-TinyLFU adaptively adjusts the ratio between its window cache and main cache~\cite{AdaptiveTinyLFU}, which enables it to self-adapt to the current characteristics of the workload.

\subsection{Set-Associative Cache}

In set associativity, the cache is divided into multiple sets, with each set holding the same relatively small number of slots, also known as ways.
A hash function maps objects to sets based on their key, and inside a set each object may be placed in any of the ways.
Our implementation supports classic LRU, timestamp LRU (in which recency is tracked through a timestamp), LFU, FIFO, and a zero-metadata approximation of LFUDA nicknamed Swap.
In the latter, a new object is placed at the left most way, whereas an access to an existing item causes it to shift one way to the left (until the first way).
The evicted item (if needed) is taken as the right most item.
Set associativity may reduce access time, simplify the code, mitigate hotspots and facilitate concurrency~\cite{AEF22}.

\subsection{Dash-Inspired Caching}

\begin{figure}
    \centering
    \includegraphics[width=0.8\linewidth]{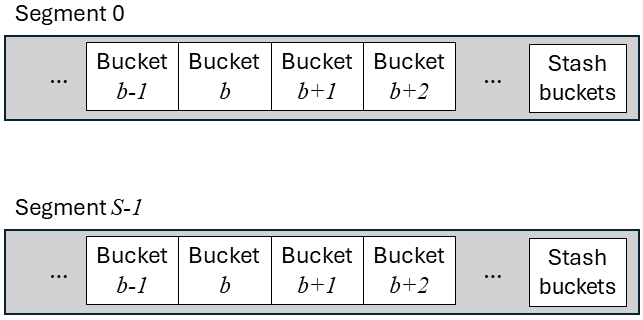}
    \caption{Dash inspired caching schematic}
    \label{fig:dash}
\end{figure}

Dash-inspired caching can be viewed as a generalization of set-associative caching, utilizing concepts from Dash hashing~\cite{Dash}.
Specifically, a Dash table is organized as a collection of $S$ segments, each of which is split into $B$ standard buckets plus $T$ stash buckets of $W$ entries, as illustrated in Figure~\ref{fig:dash}.
A data item $d$ with key $k$ is mapped into its segment by hashing $k$ using a hash function $h1()$ whose domain is $[0,\ldots,S-1]$, and is then mapped to a default bucket within the target segment using a second hash function $h2()$ whose domain is $[0,\ldots,B-1]$.

In order to insert an item with key $k$ into the table, it is first mapped into its target segment $s$ and default bucket $b$.
If $b$ is not full, then $k$ is placed into the first empty slot in $b$.
Otherwise, if $b+1$ is not full, then $k$ is placed into the first empty slot in $b+1$. 
Finally, if both $b$ and $b+1$ are full, then $k$ is placed in one of the stash buckets of segment $s$ that is not-full.
Looking up an item with key $k$ is performed similarly,
Hence, an insert or lookup operation in Dash may cost up to $2$ hash operations + $(T+2)W$ memory~accesses.

Below, we explain how we apply the Dash structure to implement a cache, as illustrated in Figure~\ref{fig:dash}.
In a simple set-associative cache, we have a single segment, and an item can only be placed in the bucket to which the hash function mapped its key.
The benefits of set-associativity is that since each bucket is typically fairly small, there is no need for complex data structures to support searching items in the cache and maintaining the metadata required to support the cache management policy. I.e., the management policy is applied on a per bucket basis.
This also simplifies handling concurrency.
Yet, the limitation of set-associativity is that buckets may not be balanced, both in the total number of objects mapped to each bucket, as well as in their popularity.
Finally, it is hard to account for variable sized objects.

Dash's basic design helps alleviate these problems.
Specifically, having multiple segments allows mapping objects to segments, e.g., based on their size and expected workload, e.g., if they can be associated with different applications or access types in a multi-tenant cache.
In the former case, each segment can be dedicated to object of similar size, whereas in the latter case, each segment can be instantiated with a different management policy, total size, as well as a different layout (the values of $B$ and $W$).

Within a bucket, the fact that an object can be placed either in the bucket it is mapped to $b$, in $b+1$, or in one of the stash buckets enable overcoming bucket imbalance with smaller bucket sizes ($W$), while keeping the insert and search time reasonably small.

Our Dash-inspired cache supports the same policies as the set-associative one: classic LRU, timestamp LRU, LFU, FIFO, and Swap.
The main difference is that these are applied on both the target bucket $b$, bucket $b+1$, and the stash buckets if needed.


A Dash cache provides an attractive case study for the Evolve framework because it exposes a rich design space with optimization opportunities along multiple dimensions. 
These include not only the cache management policy itself, but also architectural parameters such as the relationship between the bucket size ($W$) and the total number of buckets ($B$), the balance between hashed and stash buckets, the rules governing whether and where entries may spill over from a full bucket, and the choice of internal data structures.
Moreover, Dash is highly versatile: configuring the cache with no stash buckets and disallowing spillover reduces it to a conventional set-associative cache, while setting the bucket size equal to the entire cache (or segment) size effectively yields a fully associative~cache.


\section{Evaluation Methodology}
\label{sec:methodology}

To evaluate both the generated caches and the efficiency of the agentic search process itself, we standardized our deployment and hyperparameter configurations across all test workloads.

\subsection{Execution Environment}
In the measurements we report here, the agents themselves, whose work takes the bulk of the execution time in each run, were executed on Anthropic's infrastructure and is beyond our control.
Other parts of the loop were executed on a laptop running Fedora Linux 44, equipped with an Intel Core i7-8665U processor (4 cores / 8 threads, base 1.90~GHz, up to 4.80~GHz boost), 32~GB of DDR4 memory, and NVMe SSD storage.
Because this is a single shared workstation rather than an isolated server, the concurrent Rust compilation steps and the execution of the JNI-bridged Caffeine simulator share CPU and memory resources; absolute latency and throughput figures should therefore be read as indicative rather than contention-free measurements, while hit-rate results remain deterministic and unaffected by the hardware.

\subsection{LLM Agent Instantiation}
Evolve already supports out-of-the-box all models that adhere to Claude-SDK, Antigravity-SDK, and Ollama; the latter is employed by many open source models.
Since Evolve's optimization trajectory relies on the reasoning and coding capabilities of the underlying LLM, we evaluated the framework using a tiered selection of three distinct models to capture different cost-performance trade-offs:
Drawing all three tiers from a single model family holds the vendor, API, and tokenizer constant, isolating model capability as the only variable across runs.

\begin{description}
    \item[Anthropic Claude Haiku 4.5:] Serving as our high-speed, low-cost baseline, this model evaluates the framework's ability to achieve optimization through rapid iteration rather than deep initial reasoning.
    \item[Anthropic Claude Sonnet 4.6:] Functioning as our primary workhorse, this model offers strong, well-rounded capability for complex software engineering and Rust code generation at moderate cost, giving a balanced trade-off between API cost and code quality.
    \item[Anthropic Claude Opus 4.8:] Serving as our premium tier, this is the most capable model and supports extended-thinking reasoning. We employ it to determine whether the additional capability and computationally expensive deliberation yield superior architectural hypotheses that justify the higher cost.
\end{description}

\subsection{Evolutionary Parameters}
The overarching search dynamics of the Evolve framework are governed by its cycle and cohort configurations. Following an empirical grid search, we identified a configuration that balances the discovery of high-quality fronts with API token expenditures and total wall-clock runtime. 

For the core evaluations presented in this section, we configured Evolve to execute $N = 10$ continuous cycles. During the proposal phase of each cycle, the generative agent was instructed to synthesize a cohort of $M = 3$ distinct variant hypotheses. Furthermore, whenever any of the gates fail, whether due to a compilation error or a logical sanity check, we provisioned a \textit{bounded self-repair budget}.
Any variant failing the deterministic correctness gates was routed back to the agent with the precise compiler trace for up to the chosen self-repair attempts number before being permanently dropped. Detailed ablation studies analyzing the impact of these specific hyperparameters on search convergence and token consumption are available in our extended online repository~\cite{GitHub}.

\subsection{Workloads and Traces}
\label{subsec:datasets}

To evaluate the robustness and adaptability of the generated cache variants, we utilize the Caffeine simulator's synthetic trace generation capabilities. Rather than relying on static, proprietary real-world traces that can be difficult to scale or reproduce, we synthesized highly controlled workloads that model the access patterns of massive-scale distributed systems, such as CDNs (e.g., Netflix) and microblogging platforms (e.g., Twitter).

These modern, large-scale systems frequently exhibit heavy-tailed popularity distributions, which are best modeled using a Zipfian distribution. To thoroughly evaluate Evolve's architectural adaptability under different stress conditions, we generated traces with varying Zipfian skew parameters ($\alpha$).
For brevity, we present the results obtained using a skew of $\alpha = 0.99$, which represents a standard, balanced heavy-tail distribution often observed in production caching~middleware.

For our quantitative evaluations, we generated traces consisting of $500,000$ discrete requests from a pool of $25,000$ items. The cache capacities were strictly constrained up to $2,048$ items, representing realistically small operational fractions ($\approx8\%$) of the total request volume. These parameters were deliberately chosen to induce significant eviction pressure and achieve realistic target hit rates in the range of 60\% to 70\%. This rigorous constraint ensures that the performance differences between Evolve's generated variants and the human-designed baselines are statistically pronounced and reflective of true production bottlenecks.

\begin{figure*}[htbp]
  \centering 
  
  \begin{subfigure}{0.75\linewidth}
    \centering
    \includegraphics[width=\linewidth]{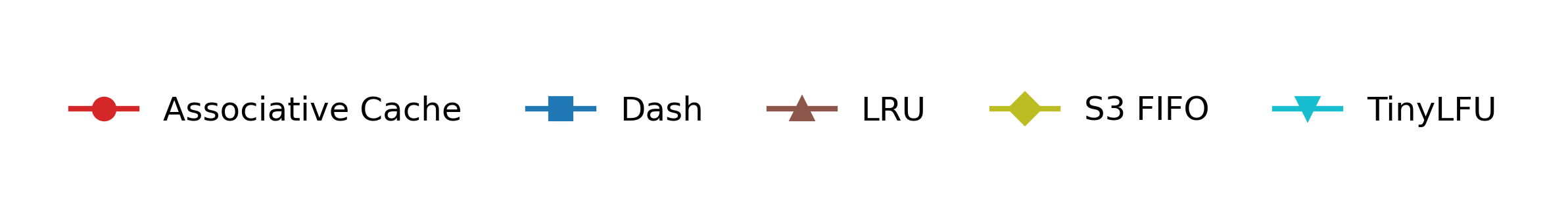}
  \end{subfigure}
  
  \vspace{1em} 
  
  \begin{subfigure}{0.49\linewidth}
    \includegraphics[width=\linewidth]{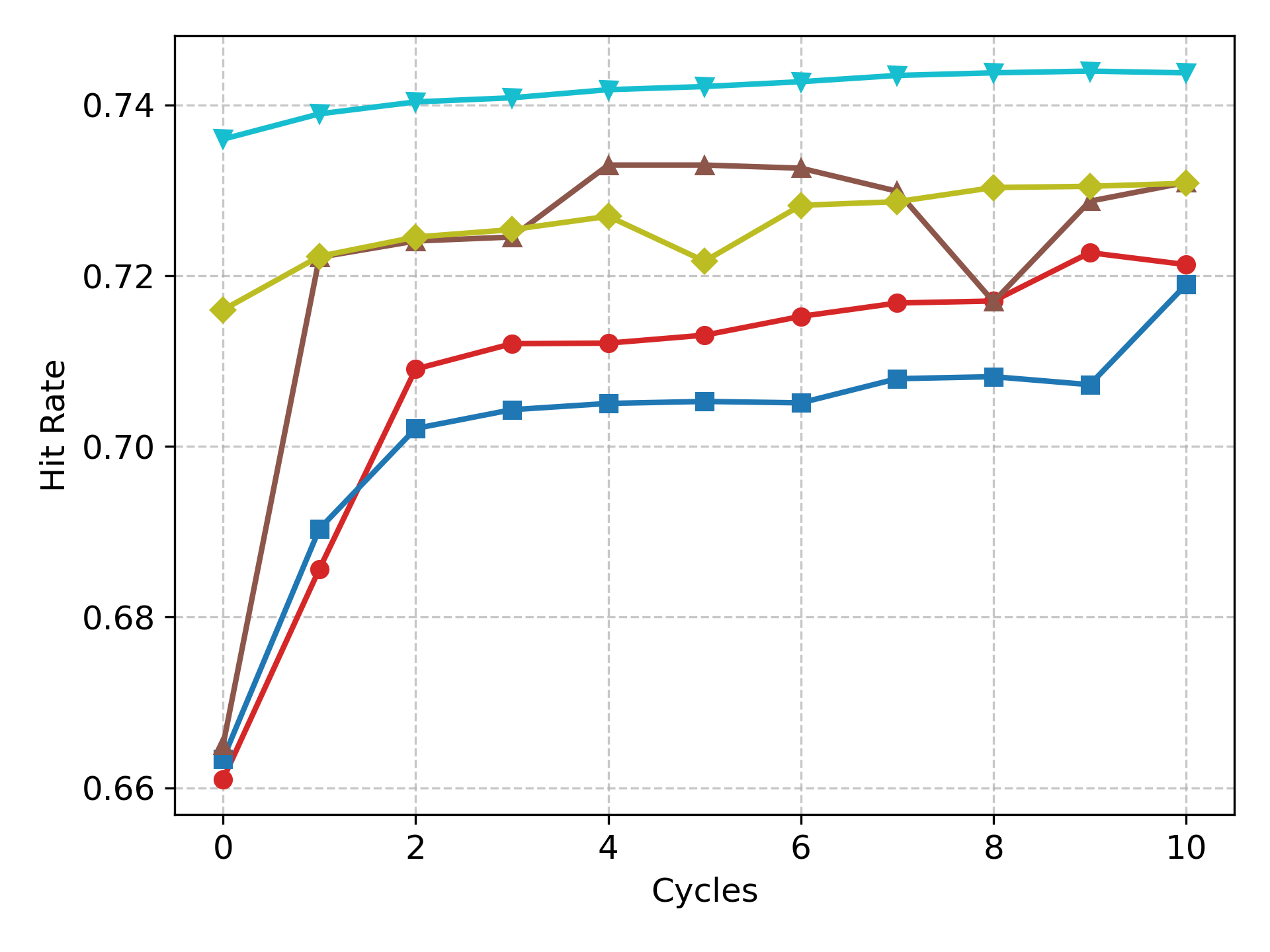}
    \caption{HR Hit Rate}
    \label{fig:hr-hitrate} 
  \end{subfigure}\hfill
  \begin{subfigure}{0.49\linewidth}
    \includegraphics[width=\linewidth]{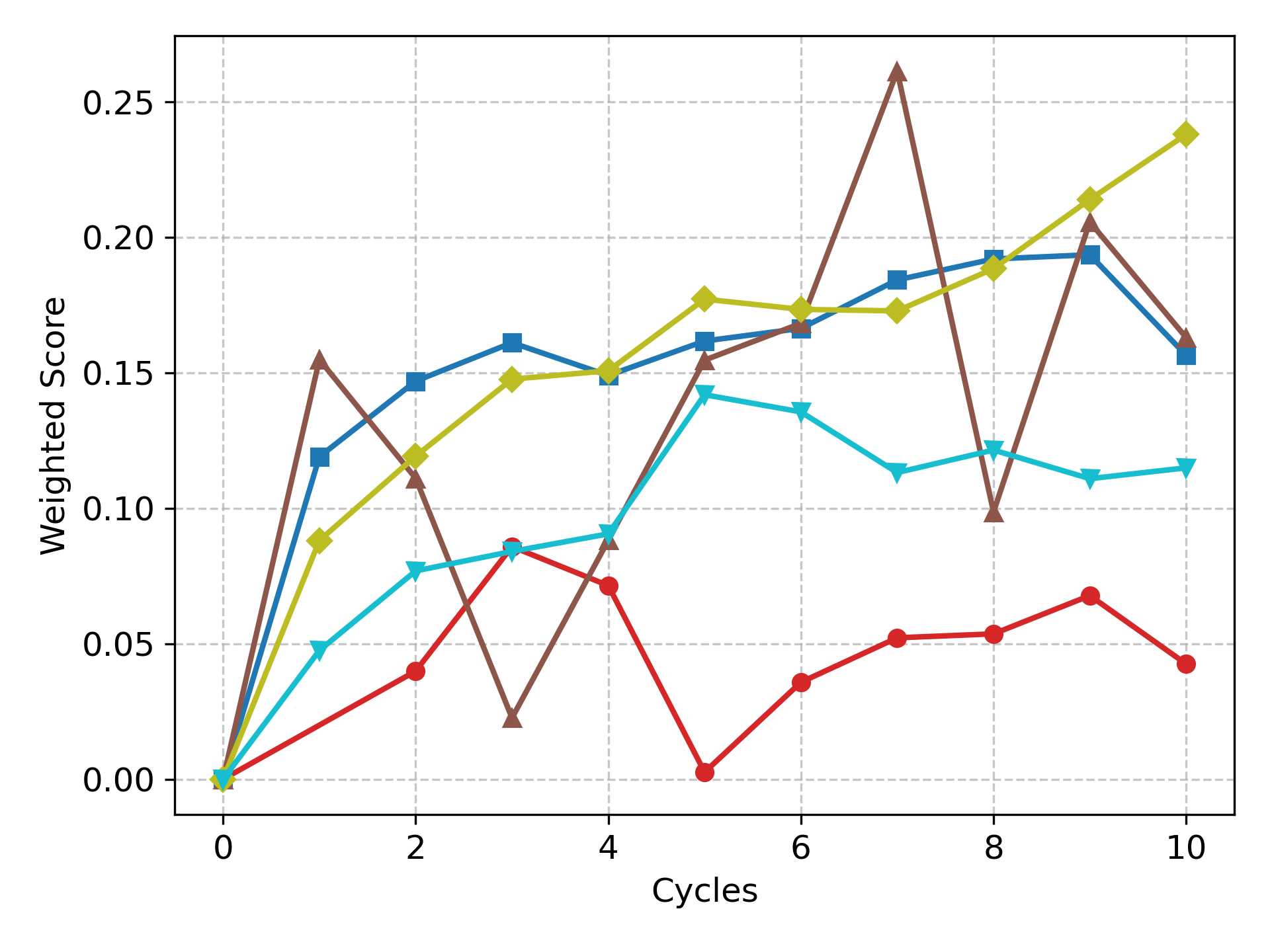}
    \caption{SC Score}
    \label{fig:sc-score}
  \end{subfigure}
  
  \vspace{1em} 
  
  \begin{subfigure}{0.32\linewidth}
    \includegraphics[width=\linewidth]{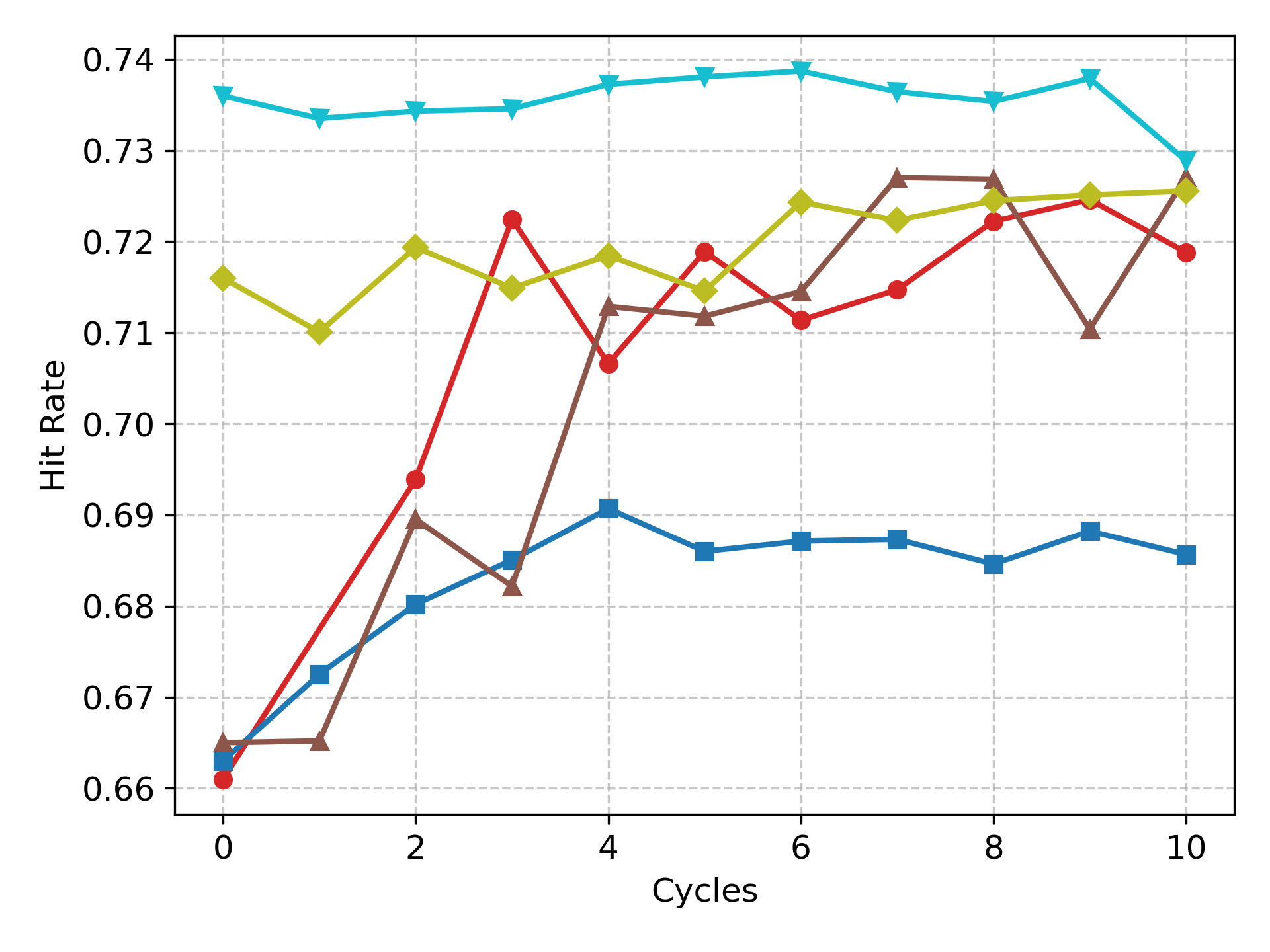}
    \caption{SC Hit Rate}
    \label{fig:sc-hitrate}
  \end{subfigure}\hfill
  \begin{subfigure}{0.32\linewidth}
    \includegraphics[width=\linewidth]{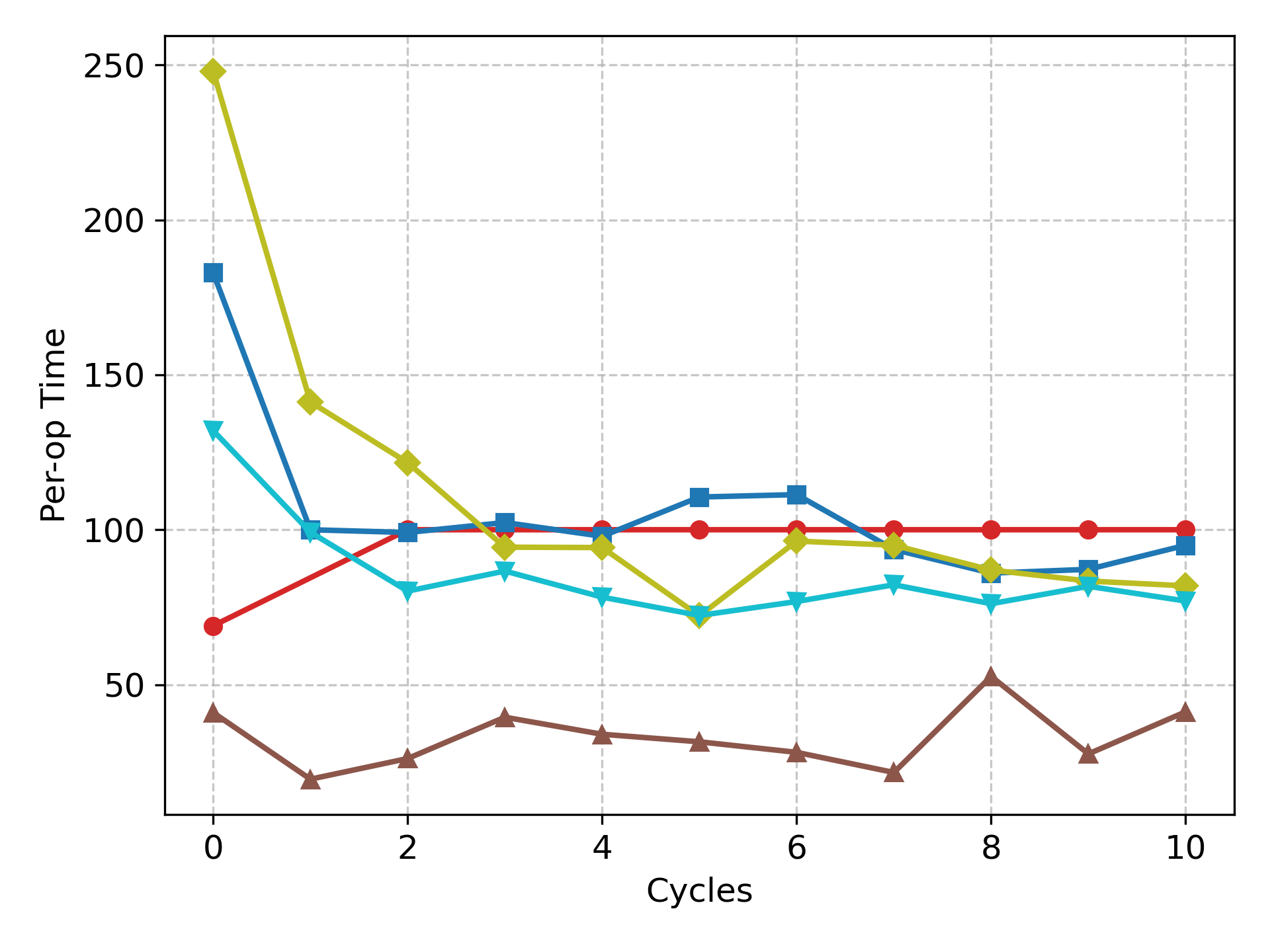}
    \caption{SC Time per Operation (Nanoseconds)}
    \label{fig:sc-throughput} 
  \end{subfigure}\hfill
  \begin{subfigure}{0.32\linewidth}
    \includegraphics[width=\linewidth]{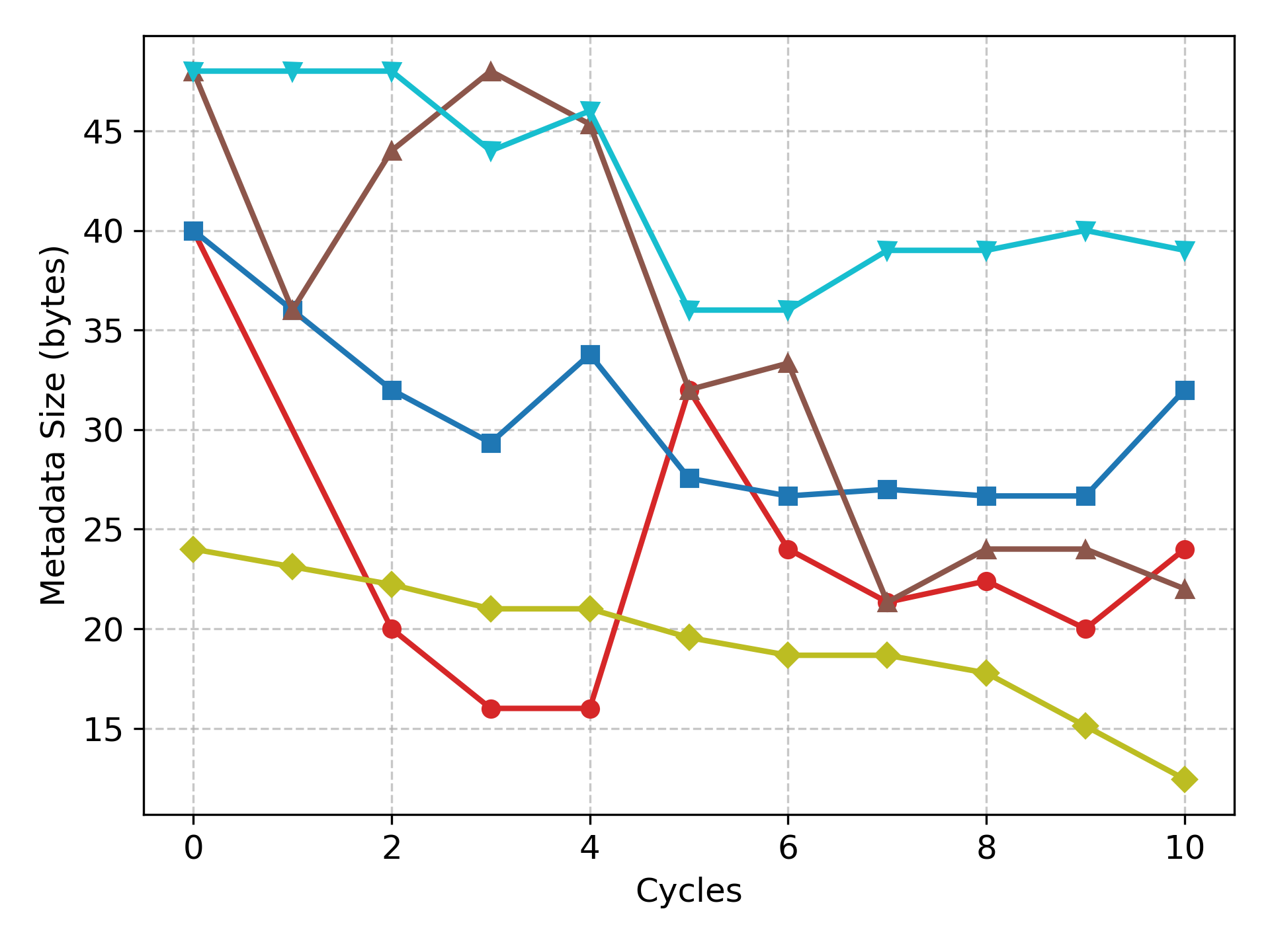}
    \caption{SC Metadata Usage (Bytes)}
    \label{fig:sc-metadata} 
  \end{subfigure}
  \vspace{0.5em}
  \caption{Score during two runs with different score functions: hit rate (HR) - \Cref{fig:hr-hitrate}, and a weighted score (SC) - \Cref{fig:sc-score}--\ref{fig:sc-metadata}.}
  \label{fig:score-breakdown}
\end{figure*}

\section{Evaluation Results}
\label{sec:evaluation}

\subsection{General Observations}
Before delving into specific results, we point out certain general observations about the optimization process as reflected in the hypotheses, insights, and \texttt{leaderboard.md} files.
These can be found in the repository~\cite{GitHub} under the \texttt{outputs/paper\_outputs} directory.

First, during a given cycle, some of the hypotheses try to improve non-winner hypotheses (and corresponding variants) from previous cycles.
It means that the LLM identified directions that it thought could be promising to explore further, even if the current instantiation was not a winner.
This is extremely important in order not to get stuck in a premature local optimum.
It also indicates that the agent demonstrated an ability to distinguish between a weak implementation of an idea and a fundamentally unpromising idea.

Second, we observed that the language-model agent responsible for hypothesis generation demonstrated substantial familiarity with the cache-management literature, including relatively recent developments. 
The agent frequently proposed design modifications inspired by established cache-management techniques, combined ideas originating from different policies, and adapted them to the specific architecture being optimized. 
In several cases, it also suggested extensions and hybridizations that went beyond the original formulations found in the literature. 
While not all such proposals ultimately proved beneficial, this behavior illustrates the potential of agentic optimization frameworks to leverage accumulated domain knowledge while exploring novel design alternatives and previously unexplored combinations of existing~techniques.

For example, in a certain run with the set-associative cache, Evolve explored adding stash buckets, playing with their number and size and promotion/demotion rules, adding a small probation buffer in front of the cache, adding ghost entries, mixing eviction policies inside the same cache for different sets and for the stash buckets vs. the main sets, as well as various approaches to reduce metadata size.

Similarly, in a certain run of the fully associative LRU cache and using the Claude Sonnet 4.6 model, Evolve quickly explored splitting the cache into a probation area and a protected area, playing with their respective size and promotion and demotion strategies, e.g., considering items frequency counts or inter-reference gaps, as well as dynamically adapting their respective sizes based on various criteria.
Other ideas included, e.g., trying CLOCK variants, examining the $k$ most LRU entries and deciding among them according to a secondary criteria, maintaining ghost entries and playing with their size and role, various admission filters, second chance eviction, capping the frequency counters (in the variants that utilize them) and applying various frequency decaying approaches, replacing recency with inter-reference recency, using SIEVE instead of LRU, some mixing and matching of the above, as well as some ideas for reducing the runtime.


Across all evaluated configurations, Evolve generated cache implementations that outperformed the baseline subjects from which it was started. We further observed a relationship between model capability and the optimization process: more capable models required fewer implementation attempts per variant and wasted less of their budget on variants that failed the correctness gates, and their advantage in final design quality grew as the objective became composed of multiple metrics. This suggests that progress in language-model reasoning and agentic capabilities can directly enhance the effectiveness of automated design-space exploration and systems optimization frameworks such as Evolve.

In order to evaluate the minimal reasoning capabilities required by Evolve, we conducted experimental runs using simpler, locally hosted open-source models, such as DeepSeek-R1-32B, Gemma-4-E2B and Gemma-4-E4B. 
These smaller models struggled significantly with the framework's correctness demands. 
None of the evaluated local models produced viable optimizations, with all generated variants eventually failing Evolve's correctness gates by cycle~2. 
Further, the variants that passed the initial syntax checks relied on superficial implementations, occasionally leaving ``TODO'' comments in the code rather than actually implementing the hypothesis. 
On the other hand, some hypothesis were reasonable, indicating that while the agent implementing the hypothesis should be more powerful, suggesting improvements, at least during the earlier cycles and for simpler policies, can be done by less powerful~models.

Simpler models currently lack the context window and logical consistency required for whole-system architectural mutation. However, we plan to continue this line of research by identifying and delegating isolated, low-complexity tasks to smaller models to reduce the optimization process costs.

We evaluate the impact of the optimization objective on Evolve's output by invoking two runs, each targeting all five subjects: an associative LRU cache, S3-FIFO, W-TinyLFU, and the Dash-inspired cache, for up to ten cycles with a cohort of three hypotheses per cycle.
The campaigns differ only in the fitness objective passed to the rank phase.
The first, denoted \emph{HR}, optimizes hit rate alone.
The second, denoted \emph{SC}, optimizes a weighted score that aggregates the relative change across three dimensions: 60\% hit rate, 20\% metadata footprint, and 20\% throughput (per-operation time).
Figure~\ref{fig:score-breakdown} traces the per-cycle winners of both runs, averaged over the models run per subject, with the baseline at cycle 0.

\begin{figure*}[]
  \centering 
  
  \begin{subfigure}{0.8\linewidth}
    \centering
    \includegraphics[width=\linewidth]{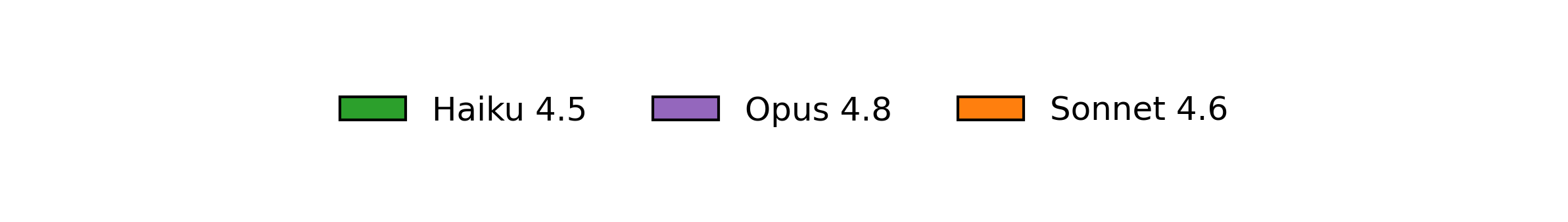}
    \label{fig:legend-0} 
  \end{subfigure}
  
  \vspace{0.1em} 
  
  \begin{subfigure}{0.32\linewidth}
    \includegraphics[width=\linewidth]{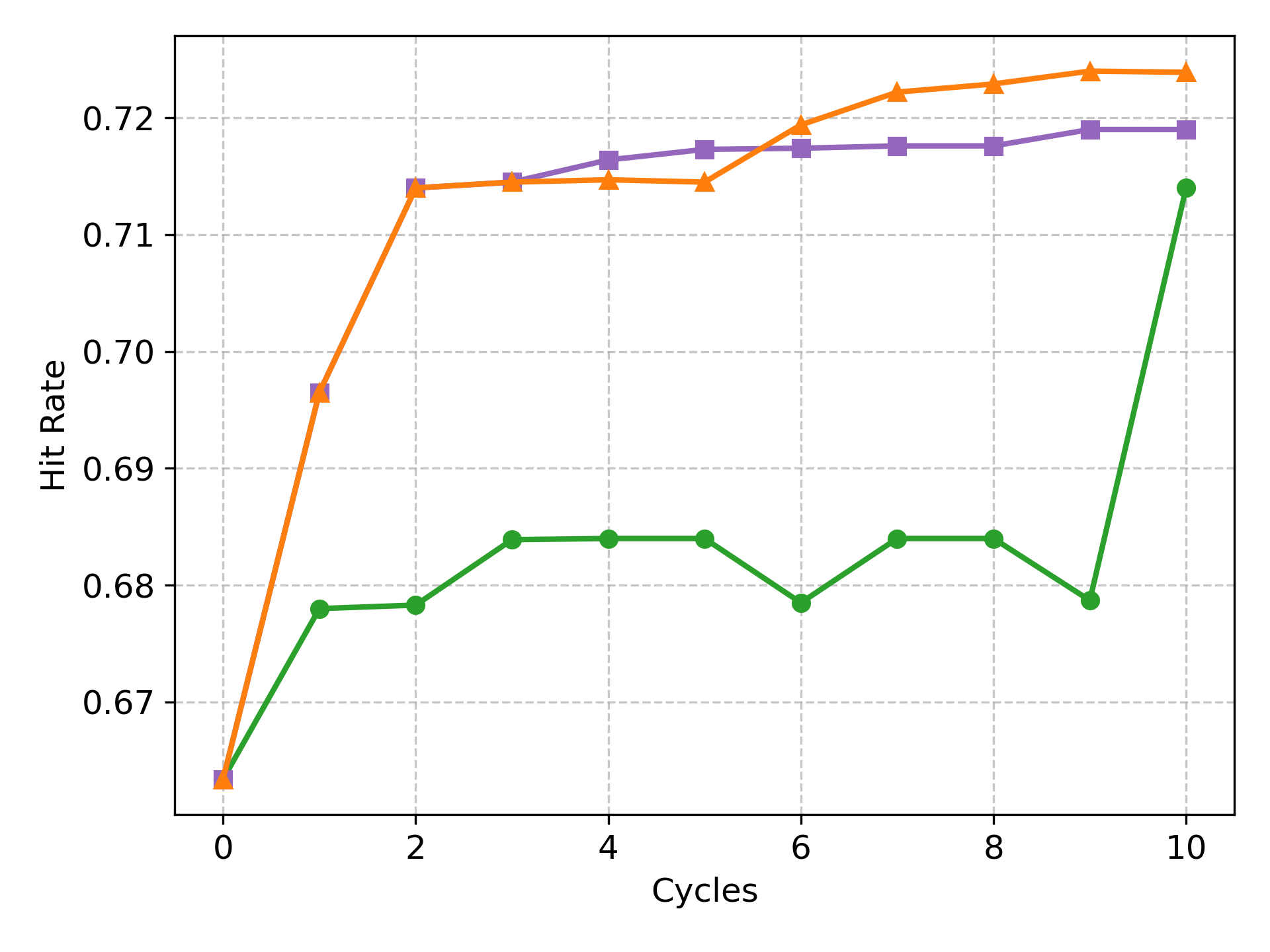}
    \caption{Dash}
    \label{fig:hitrate-dash}
  \end{subfigure}\hfill
  \begin{subfigure}{0.32\linewidth}
    \includegraphics[width=\linewidth]{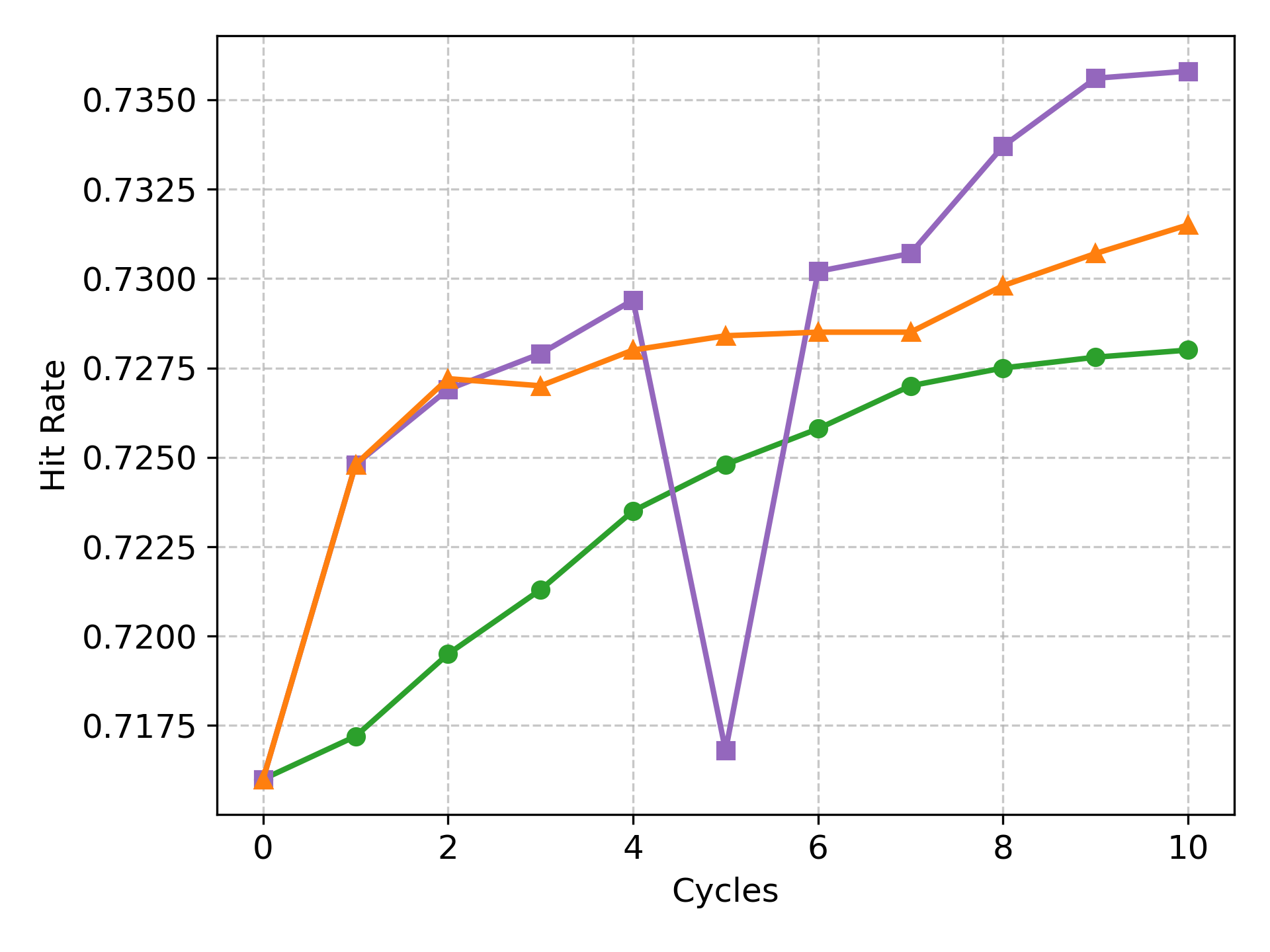}
    \caption{S3 FIFO}
    \label{fig:hitrate-s3_fifo}
  \end{subfigure}\hfill
  \begin{subfigure}{0.32\linewidth}
    \includegraphics[width=\linewidth]{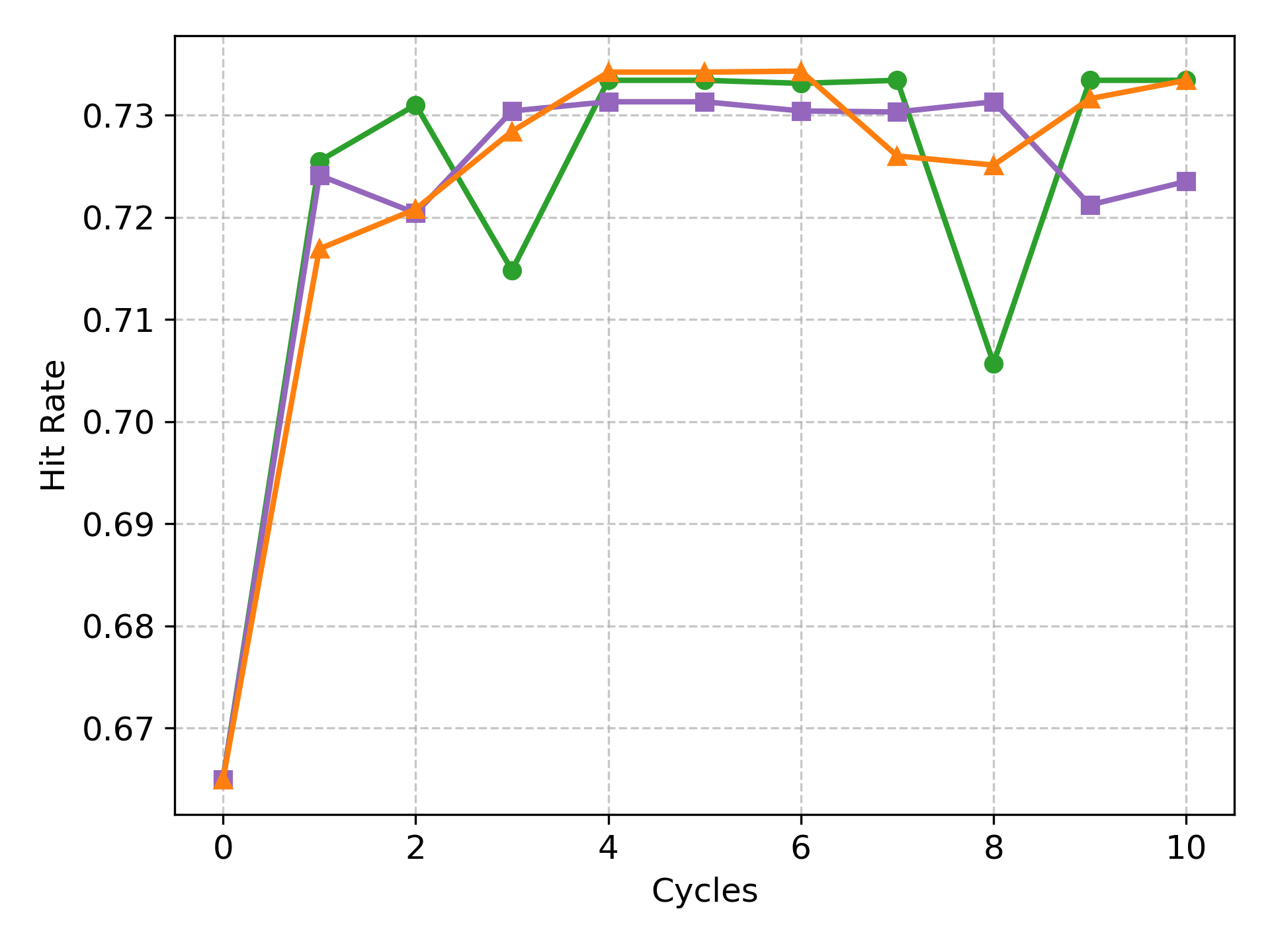}
    \caption{LRU}
    \label{fig:hitrate-lru}
  \end{subfigure}\hfill
  \begin{subfigure}{0.32\linewidth}
    \includegraphics[width=\linewidth]{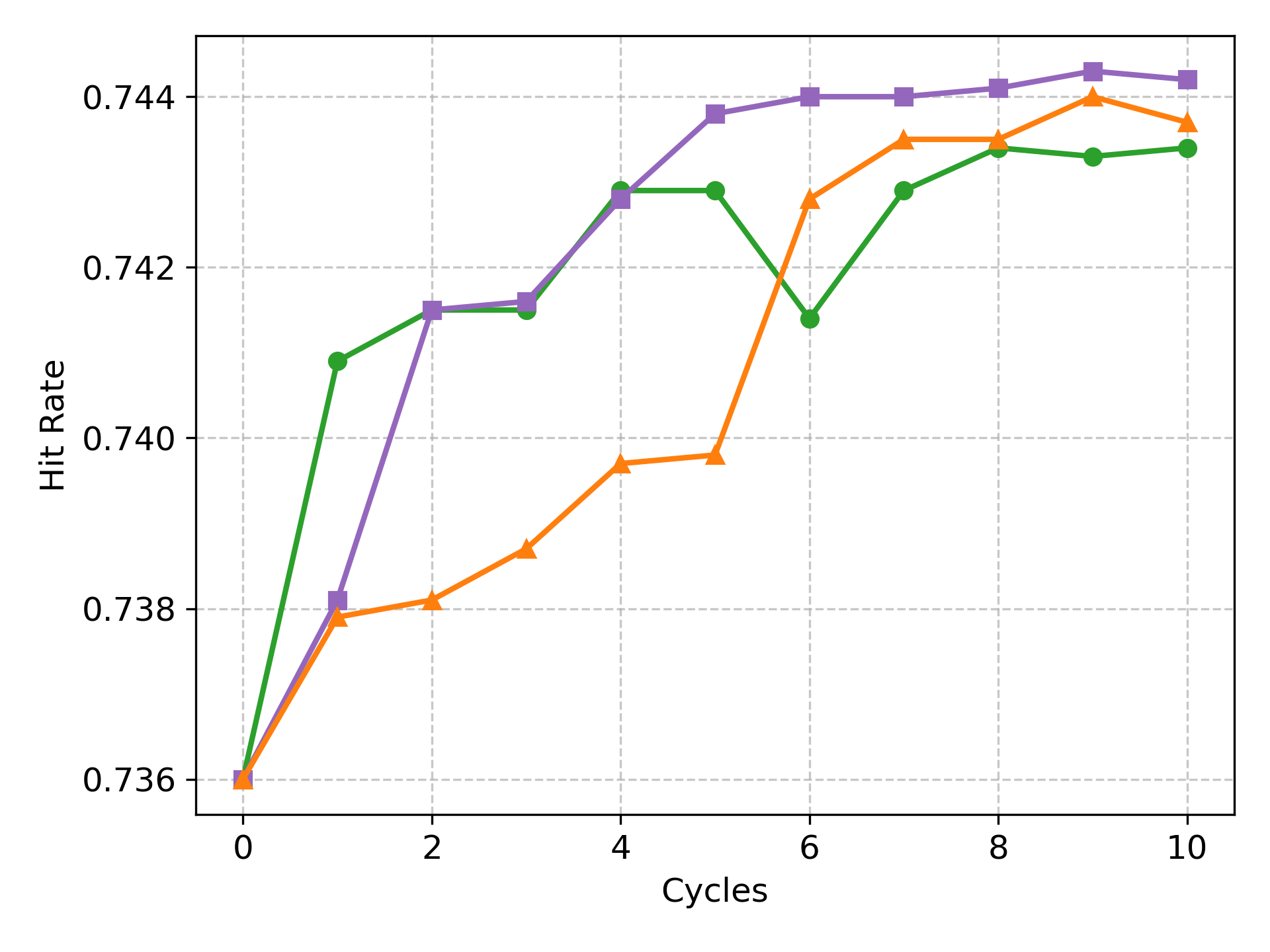}
    \caption{TinyLFU}
    \label{fig:hitrate-tinylfu}
  \end{subfigure}\hfill
  \begin{subfigure}{0.32\linewidth}
    \includegraphics[width=\linewidth]{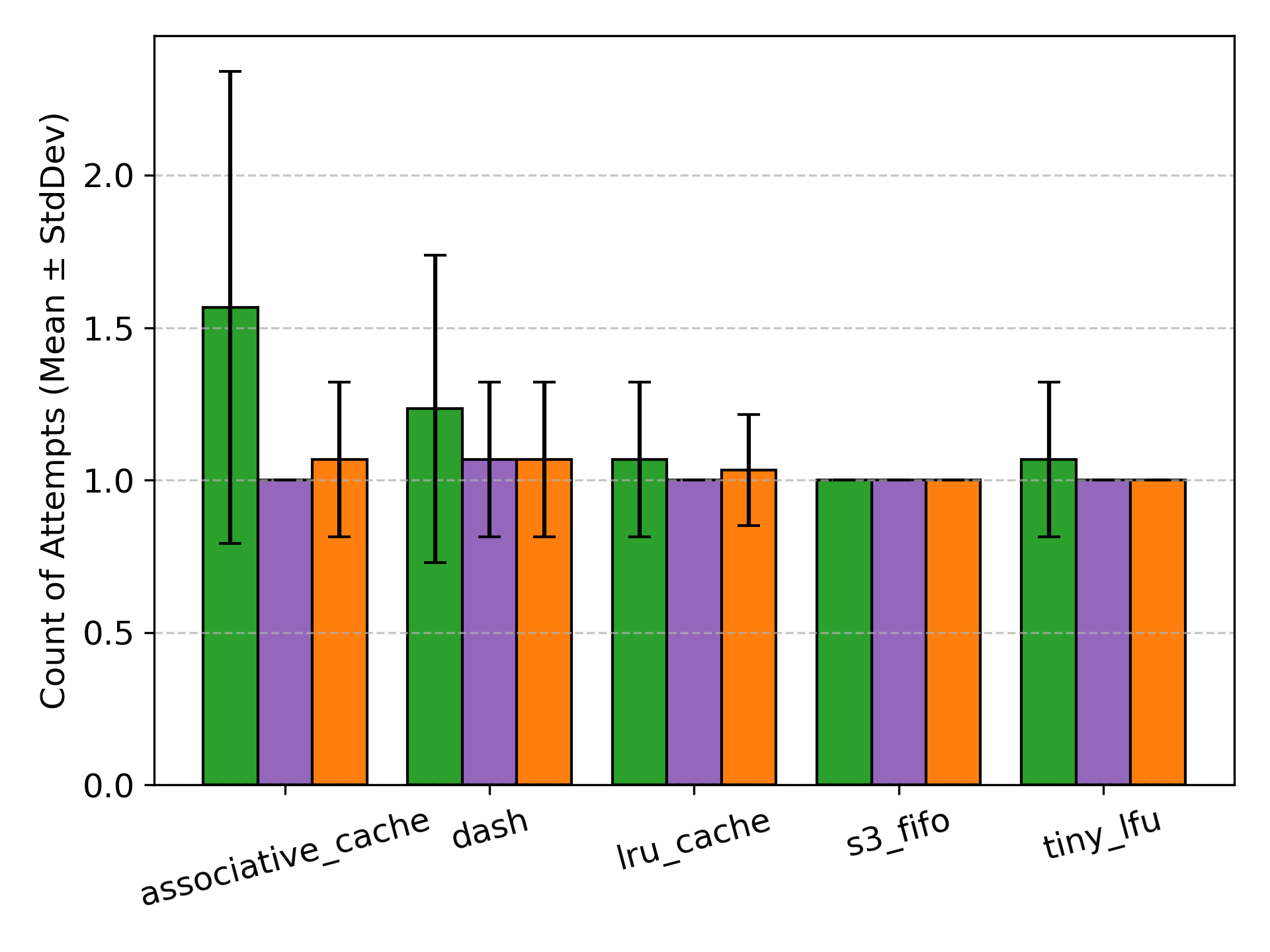}
    \caption{Attempts per Cycle}
    \label{fig:count-attempts}
  \end{subfigure}\hfill
    \begin{subfigure}{0.32\linewidth}
    \includegraphics[width=\linewidth]{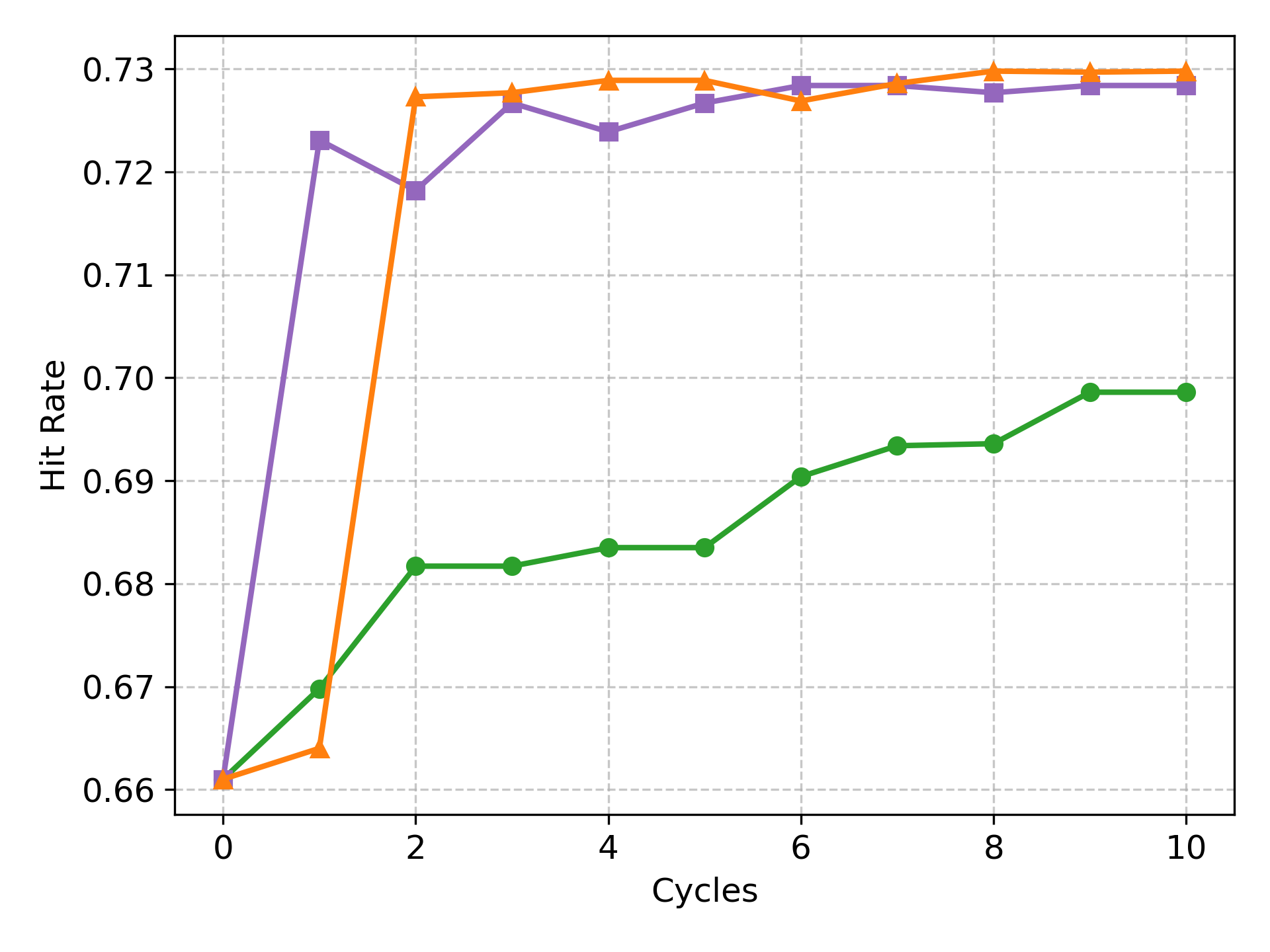}
    \caption{Associative}
    \label{fig:hitrate-associative}
  \end{subfigure}\hfill
  
  \vspace{0.5em}
  \caption{The improvement for each subject's hit rate, for each LLM Model evaluated in the HR run. Each data point represent the best result of the current cycle. We emphasize that the global winner variant is always maintained throughout all cycles. An occasional drop in the graph highlights the fact that the hypothesis-generation agent takes ("educated") chances while it explores the search space.}
  \label{fig:model-quality}
\end{figure*}

\subsubsection{Hit-Rate Campaign}
Under the HR objective, shown in ~\cref{fig:hr-hitrate}, every subject improves quickly in the early cycles and then plateaus. Most of the gain is captured within the first one to three cycles, after which the frontier flattens.
Note that the magnitude of improvement is inversely related to the initial quality of the baseline.
The two baselines that achieve the lowest hit rate, the fully associative LRU and Dash, both starting near a $0.66$ hit rate—gain the most, climbing to roughly $0.73$ and $0.72$ respectively (up to $+6.8$ and $+6.0$ percentage points for the best variant).
S3-FIFO, a stronger $0.72$ baseline, improves by about $1.5$ percentage points, while W-TinyLFU, already close to the state of the art at $0.74$, improves by under one percentage point.
In short, Evolve recovers most of the available headroom where it exists and offers diminishing returns as the baseline approaches the frontier. 
It should be noted that there is a limit to the maximum possible hit rate, even for a clairvoyant policy~\cite{Belady}.
The per-cycle winner is not strictly monotonic: a later cycle occasionally yields a winner with a lower hit rate than an earlier one (the LRU line dips around cycle~8 before recovering), consistent with the leader-board behavior in Table~\ref{tbl:leaderboard}; the global best is always retained. The agent is aware of the number of cycles remaining, and can attempt high-risk-high-reward hypothesis near the end of the run.

\subsubsection{Weighted-Score Campaign}
Under the SC objective the picture becomes multi-dimensional.
Hit-rate gains are more muted and, for the already-strong subjects, can regress slightly (Figure~\ref{fig:score-breakdown}c): W-TinyLFU drifts from $0.736$ down to about $0.73$ and Dash's hit rate dips after cycle~4, because the agent is now willing to trade raw hit rate for cheaper metadata and faster operations.
The throughput and metadata panels (Figures~\ref{fig:score-breakdown}d and~\ref{fig:score-breakdown}e) show where the weighted score comes from.
Per-operation time falls substantially: S3-FIFO drops from $248$ to about $75$ (roughly $3\times$), Dash from $183$ to about $95$, and W-TinyLFU from $132$ to about $76$, while LRU, already cheap at $\approx 41$, stays flat.
Metadata per entry is reduced across the board (Dash $40\!\to\!28$ bytes, W-TinyLFU $48\!\to\!36$, LRU $48\!\to\!40$) and falls most sharply for S3-FIFO ($24\!\to\!\approx 15$).
Consequently the composite weighted score climbs for every subject (Figure~\ref{fig:score-breakdown}b), most steeply for S3-FIFO, which reaches about $0.22$.
These per-subject lines average the Haiku, Sonnet and Opus runs; the single best variant found is leaner still, on S3-FIFO it reaches a per-operation time of $23$, near-zero metadata, and a weighted score of $0.35$.

\subsection{Effect of Model Capability}
\label{subsec:model-capability}
To isolate the effect of model capability, we repeated each subject's hit-rate run with three tiers of the same model family, Claude Haiku 4.5, Sonnet 4.6, and Opus 4.8, holding the vendor, API, tokenizer, and all evolutionary parameters constant. 
\Cref{fig:model-quality} shows the resulting per-subject hit-rate trajectories by model.

The optimization trajectory highlights a clear trade-off between model capability and the quality of algorithmic reasoning. \textbf{Claude Opus 4.8} consistently discovered the highest-performing architectures, justifying its higher computational cost through superior design-space exploration and complex hypothesis generation. \textbf{Claude Sonnet 4.6} functioned as a highly capable workhorse, closely trailing Opus and offering a balanced trade-off between API cost and code quality. In contrast, \textbf{Claude Haiku 4.5} exhibited a more erratic optimization path; while it iterated rapidly, it frequently struggled to escape local optima or successfully implement sophisticated algorithmic combinations.

For the pure hit-rate objective, the three tiers converged to similar final hit rates.
On every subject the spread between the best and worst model at the final cycle stayed within roughly one percentage point: all three tiers landed at $0.72$--$0.73$ on the LRU cache and at $\approx 0.744$ on W-TinyLFU.
For a simple objective on these Zipfian workloads, even the smallest model found most of the available improvement, although its trajectory was noisier and it typically needed more cycles to get there.

Model capability matters little for a single, easy-to-grade objective, where rapid execution-grounded iteration lets even a small model close most of the gap, but it becomes decisive as the objective space grows and the agent must reason about competing trade-offs.
This favors matching model tier to task: a lightweight model suffices for narrow hit-rate refinement, while multi-objective specialization rewards the stronger reasoning of a premium tier.

\subsection{API Cost and Runtime Efficiency}
\label{subsec:api-cost-runtime}

\begin{figure*}[htpb]
  \centering 

  \begin{subfigure}{0.8\linewidth}
    \centering
    \includegraphics[width=\linewidth]{figures/model-legend.png}
    \label{fig:legend-0} 
  \end{subfigure}
  
  \vspace{0.1em} 

  \begin{subfigure}{0.24\linewidth}
    \includegraphics[width=\linewidth]{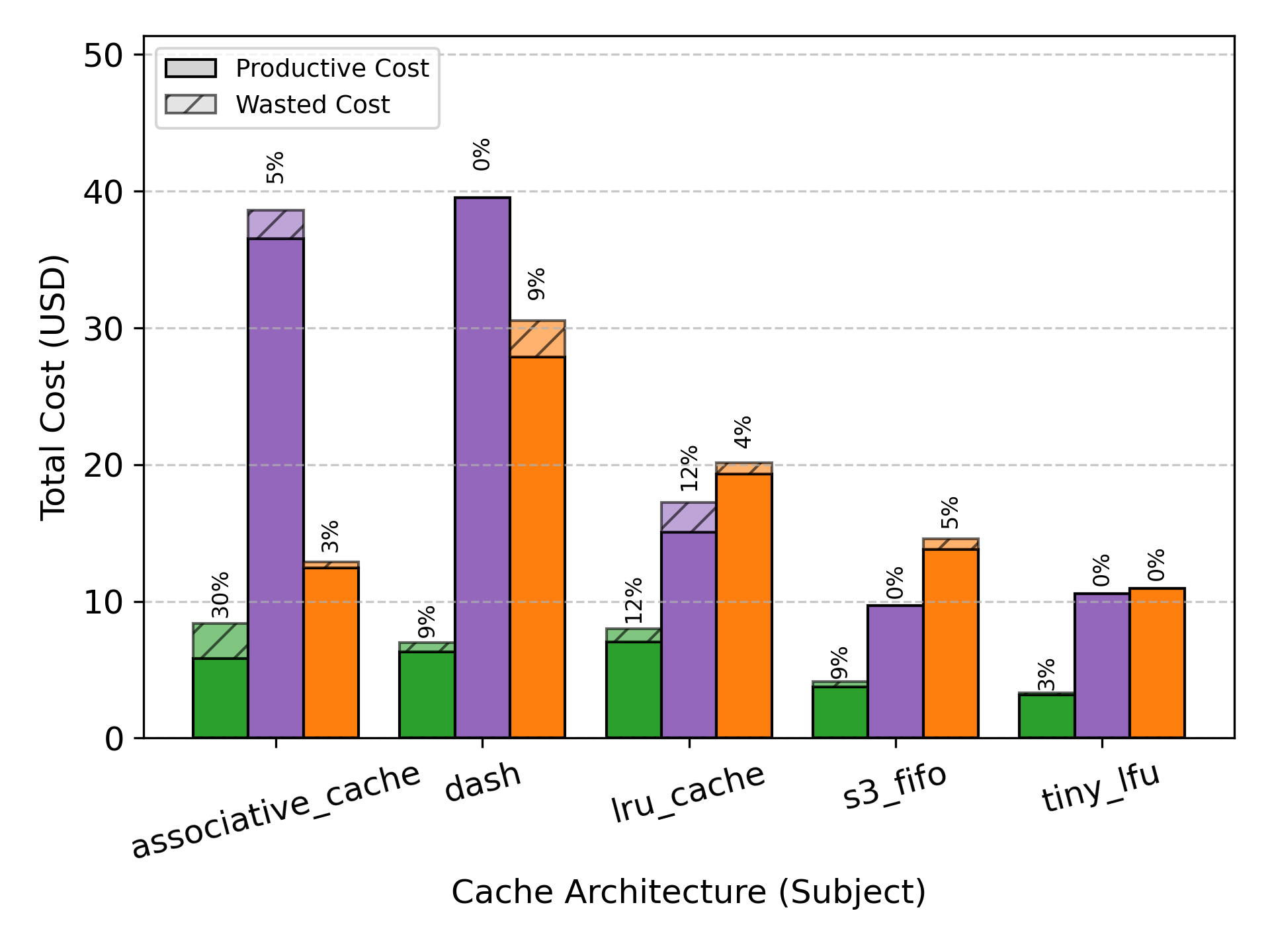}
    \caption{Wasted Cost}
    \label{fig:wasted-cost}
  \end{subfigure}\hfill
  \begin{subfigure}{0.24\linewidth}
    \includegraphics[width=\linewidth]{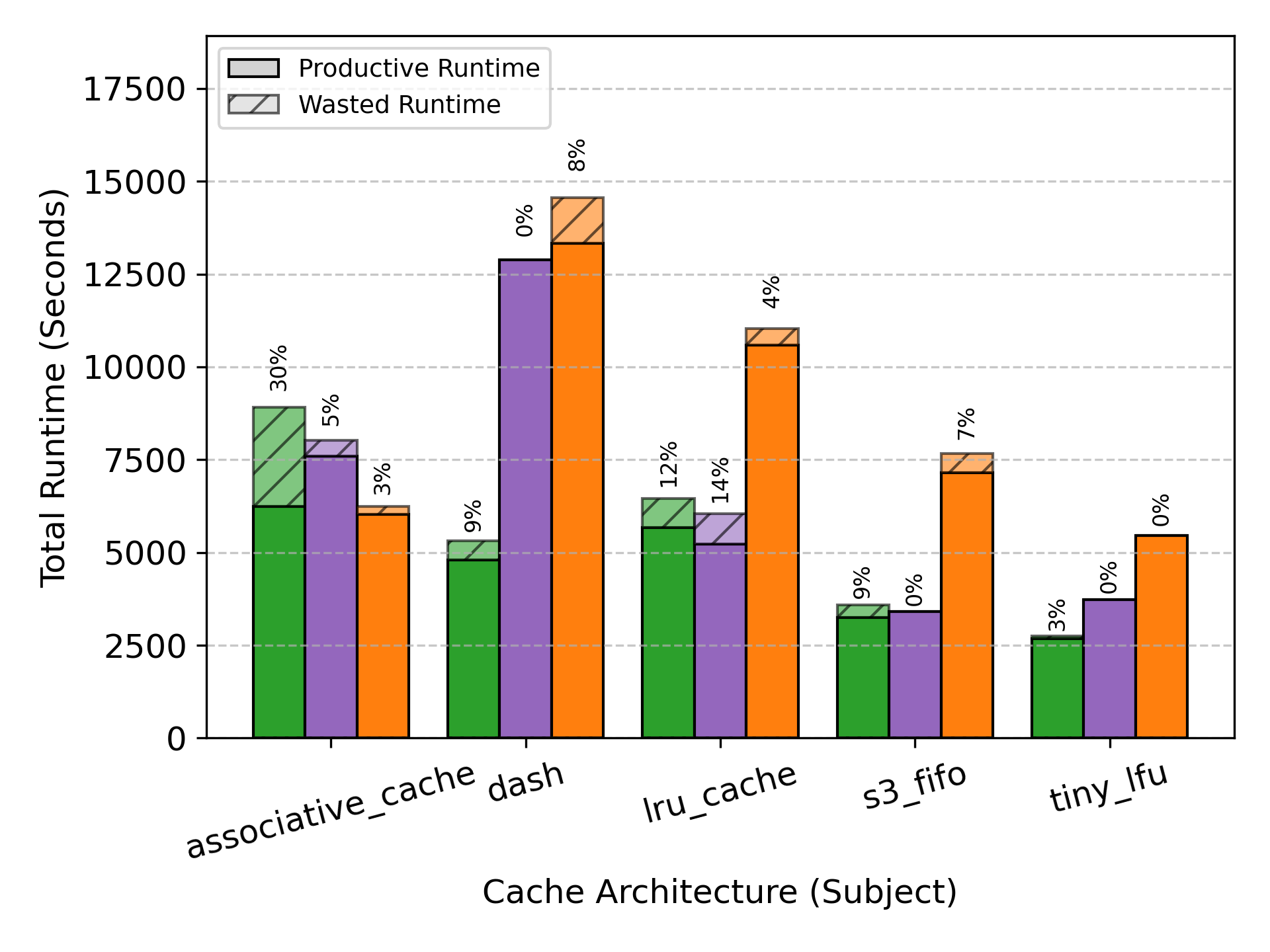}
    \caption{Wasted Runtime}
    \label{fig:wasted-runtime}
  \end{subfigure}\hfill
  \begin{subfigure}{0.24\linewidth}
    \includegraphics[width=\linewidth]{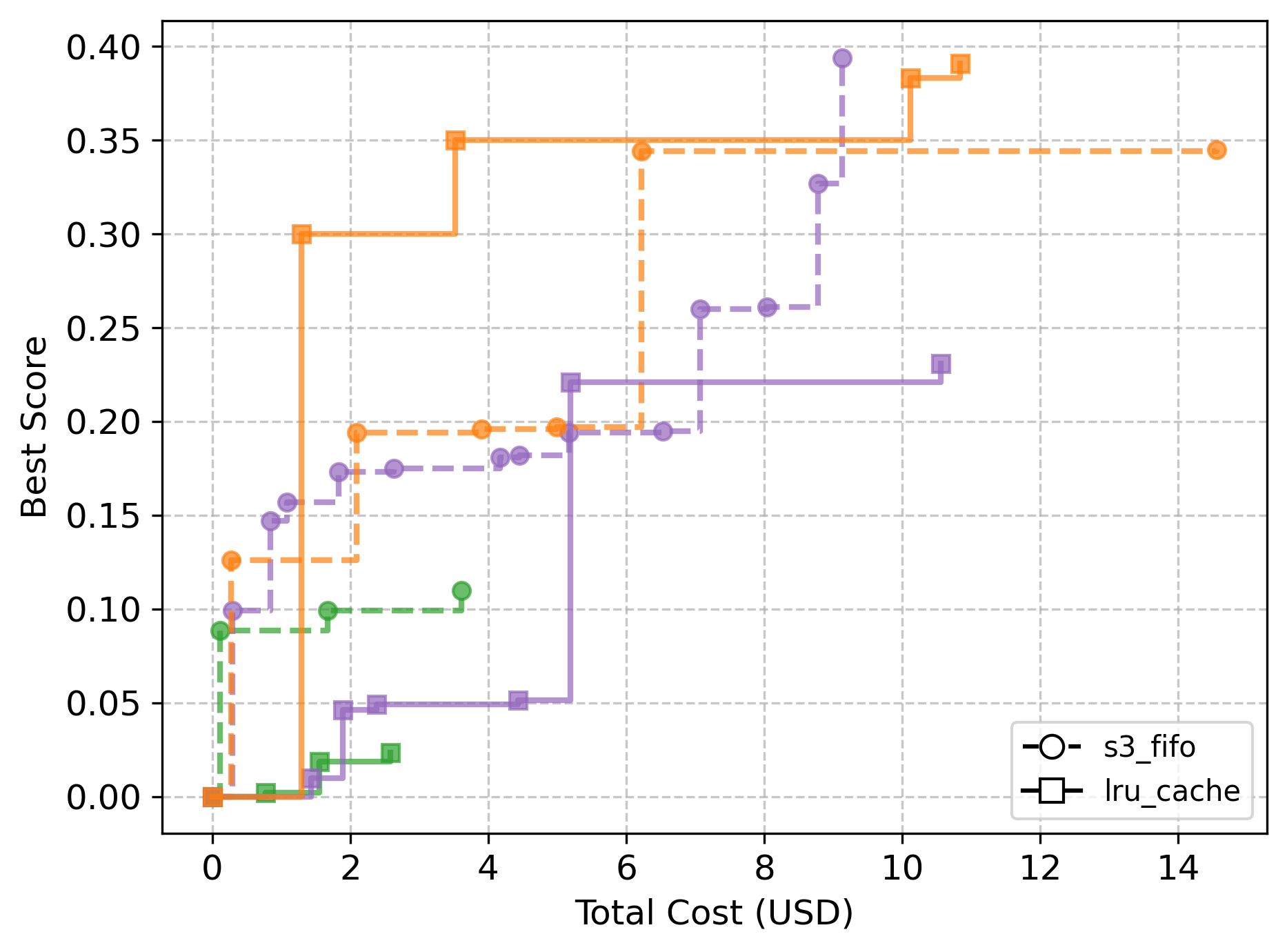}
    \caption{Cost Pareto}
    \label{fig:cost-pareto}
  \end{subfigure}\hfill
  \begin{subfigure}{0.24\linewidth}
    \includegraphics[width=\linewidth]{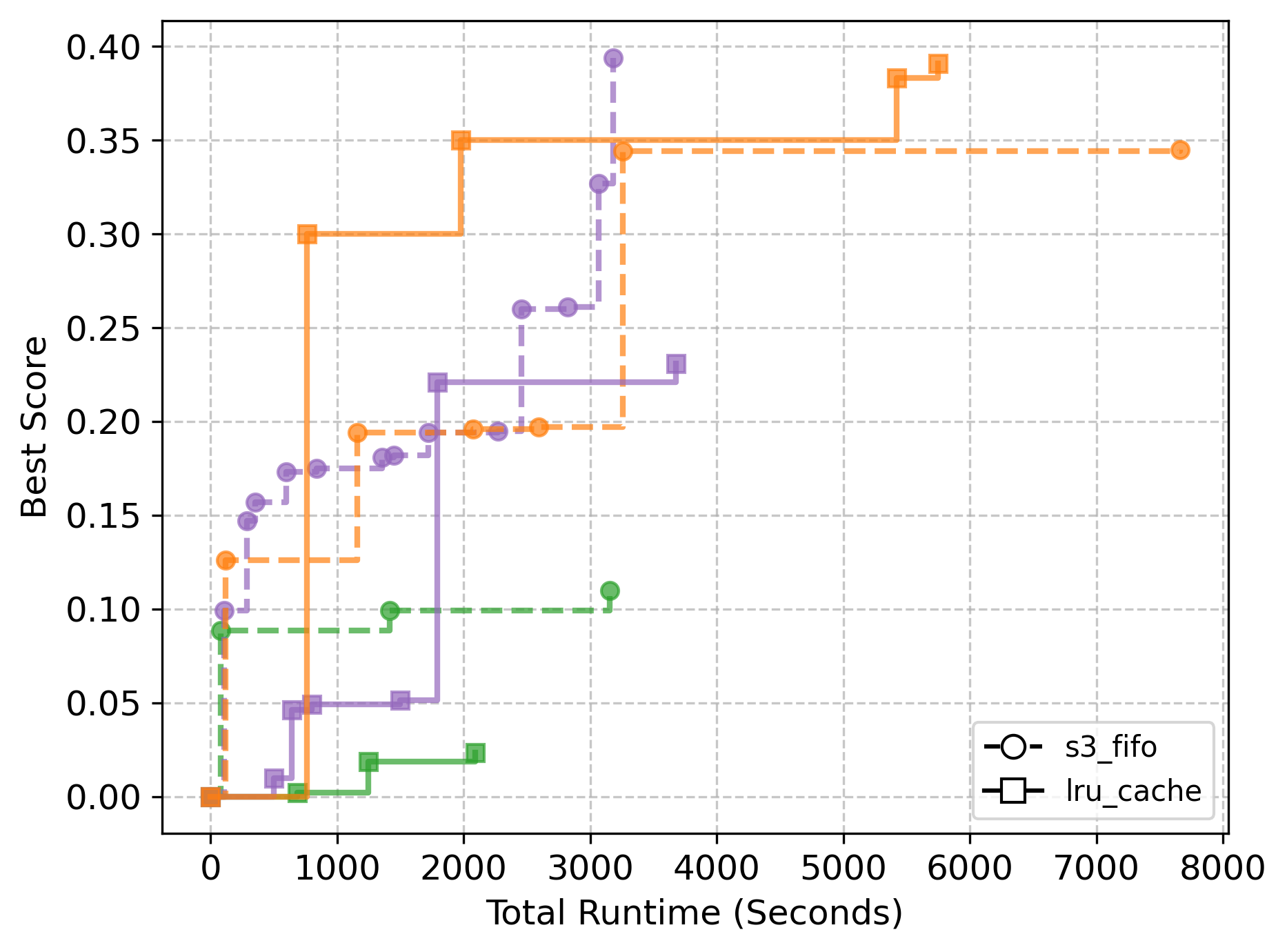}
    \caption{Score Pareto}
    \label{fig:runtime-pareto}
  \end{subfigure}
  
  \vspace{0.5em}
  \caption{Model efficiency during the SC runs. "Wasted Runtime" and "Wasted Cost" are caused by attempts to implement a variant that failed to pass validation. Each variant is allowed multiple attempts and later attempts may succeed. For the Pareto plots, we consider the total runtime or cost required to generate a specific variant during the run, including all previous variants and attempts. For clarity, for the Pareto plots we only display lru\_cache and tiny\_lfu, which are respectively the least and most complex policies. As mentioned, additional plots and the raw results have been made available online~\cite{GitHub}.}
  \label{fig:operational-efficiency}
\end{figure*}

To contextualize the operational overhead of the Evolve framework, we analyze the tradeoffs between optimization quality, computational runtime, and monetary API costs. As depicted in the Pareto fronts for both cost and runtime (see~\cref{fig:cost-pareto} and~\cref{fig:runtime-pareto}), there is a pronounced stratification among the evaluated language models. The Opus and Sonnet models achieve the highest overall weighted scores, establishing the upper boundary of the Pareto front. However, this premium performance necessitates significantly higher API token expenditures and longer overall execution times. Conversely, Claude Haiku 4.5 offers rapid iteration cycles and minimal financial cost, but its generated variants plateau at lower fitness scores, making it suitable primarily for constrained budgets where only marginal hit-rate improvements are required. Therefore, Claude Sonnet 4.6 emerges as a well balanced choice, capturing the majority of Opus's performance, even beating it in some cases, while maintaining a runtime and cost profile close to that of Haiku.

Beyond absolute cost and runtime, the efficiency of the generative agent heavily dictates the framework's overall viability, as illustrated by the wasted cost and wasted runtime evaluations in~\cref{fig:wasted-cost} and~\cref{fig:wasted-runtime}. The wasted cost metric highlights the fraction of the budget consumed by variants that fail to pass the deterministic correctness gates or exhaust their self-repair loops. Less capable models exhibit a significantly higher wasted cost, spending a larger proportion of their token budget generating syntactically invalid or semantically flawed Rust code. The wasted runtime is related, although it highlights that runtime is not exactly proportional to cost, with Sonnet providing similar runtime to Haiku with increased cost, but also better performances, being a good middle ground.

In ~\cref{fig:count-attempts} we plot the mean and standard deviation for the number of attempts required to implement a variant, based on the model used. As expected, the higher quality models usually require less attempts, in some cases always requiring only a single attempt (when the standard deviation is 0).

\section{Related Work}
\label{sec:related}

\subsection{Cache Related Research}

Classical cache replacement policies have been studied extensively and include a wide range of approaches that balance recency, frequency, and cost considerations. 
Representative examples include LRU~\cite{LRU}, LFU~\cite{WebCacheSurvey}, WLFU~\cite{WLFU}, 2Q~\cite{2Q}, LRU-K~\cite{LRUK}, LFUDA~\cite{LFUDA}, LFRU~\cite{LFRU}, GD~\cite{GD}, GDSF~\cite{GDSF}, and the more recent SIEVE~\cite{SIEVE}. 
Together, these algorithms illustrate the evolution of cache management techniques, from simple recency and frequency based heuristics to more sophisticated strategies that incorporate object costs, admission policies, and workload characteristics.

The need to cope with unknown and dynamically changing workloads has further motivated the development of adaptive cache replacement policies that can adjust their behavior in response to observed access patterns. Notable examples include ARC~\cite{ARC}, w-TinyLFU~\cite{wTinyLFU,AdaptiveTinyLFU}, Car~\cite{car}, FRD~\cite{FRD}, Hyperbolic~\cite{Hyperbolic}, AdaptSize~\cite{AdaptSize}, LIRS~\cite{LIRS}, and DLIRS~\cite{DLIRS}. These approaches employ a variety of mechanisms, including dynamic parameter tuning, adaptive balancing between recency and frequency, and workload-aware admission and eviction decisions, to maintain high cache efficiency across diverse operating conditions.

More recently, machine learning based cache replacement policies have been proposed to better capture complex workload characteristics and improve decision making beyond traditional heuristics. 
Representative examples include LHD~\cite{LHD}, LRB~\cite{LRB}, LeCar~\cite{LeCar}, ALPS~\cite{ALPS}, HALP~\cite{HALP}, GL-Cache~\cite{GL-Cache}, MAT~\cite{MAT}, Baleen~\cite{Baleen}, OmniCache~\cite{OmniCache}, and HR-Cache~\cite{HR-Cache}. 
These approaches leverage techniques such as online learning, predictive modeling, and reinforcement learning to estimate the future value of cached objects and adapt to changing access patterns over time.


Our work goes beyond the above mentioned papers as we developed an agentic framework that can automatically explore the entire design space, rather than just the cache management policy.
This includes the cache organization, internal data structure, implementation, and the interplay between all of them.
It generates a trail of thought and insights, as well as its own recommendation for the best resulting cache.

Hardware caches are almost always organized as set-associative caches~\cite{HS89}.
In contrast, most software managed caches are fully associative.
However, over the years, there have been several works proposing to organize software managed caches as set-associative as well, citing benefits such as simpler and faster lookup as well as simplified concurrency handling~\cite{AEF22,BDFT23}.

\subsection{Agentic Frameworks}

Our work is also related to prior research on automated systems optimization and design-space exploration. 
A long line of work has sought to reduce the burden of manual tuning by automatically searching large configuration spaces using techniques such as Bayesian optimization, evolutionary search, and machine learning. 
Examples include systems such as CherryPick~\cite{CherryPick}, which automatically identifies cost-effective cloud configurations for data analytics workloads, and OtterTune~\cite{OtterTune}, which leverages machine learning to optimize database management systems. 
These approaches demonstrate that automated search can effectively navigate complex optimization spaces and often discover configurations that rival or surpass those obtained through manual expert tuning.

More recently, advances in language-model-based agents have enabled a new class of systems that can reason about software artifacts, generate code, execute experiments, and refine their behavior based on observed outcomes.
Reflexion~\cite{Reflexion} demonstrated that agents can improve performance by explicitly reflecting on prior successes and failures, while SWE-agent~\cite{SWE-agent} showed that language-model agents can autonomously interact with software repositories, execute tests, and generate code modifications.
AlphaEvolve~\cite{AlphaEvolve} further extended these ideas to algorithmic discovery, combining language models with evolutionary search to iteratively generate, evaluate, and refine candidate implementations. 
Collectively, these works highlight the potential of closed-loop agentic systems that leverage execution feedback to guide future exploration.

Evolve builds upon these ideas but targets the domain of cache design and optimization. 
Similar to Reflexion and AlphaEvolve, Evolve maintains and exploits knowledge gathered from previous cycles to guide future exploration. 
Candidate cache variants are generated, compiled, benchmarked, and analyzed, with the resulting observations distilled into insights that influence subsequent hypotheses.
Unlike prior agentic frameworks, however, Evolve is specifically designed for systems design-space exploration, allowing it to reason not only about code modifications but also about architectural choices, cache-management policies, metadata structures, and workload-dependent tradeoffs. 
The result is an end-to-end framework capable of automatically discovering and generating complete cache implementations tailored to specific workloads and optimization objectives.

\section{Discussion}
\label{sec:discussion}

\subsection{Summary}

In this paper, we presented Evolve, an agentic framework that automates the refinement and optimization of cache implementations based on representative workloads and user-defined performance objectives. 
Evolve employs an iterative optimization process that explores alternative cache designs, evaluates them across multiple performance dimensions, and balances competing objectives through configurable metric weighting and prioritization. 
By combining language-model-driven design exploration with empirical evaluation and feedback, Evolve is able to navigate a rich cache design space encompassing management policies, architectural choices, and implementation tradeoffs.

A key characteristic of Evolve is that its output is not merely a recommendation or a set of tuning parameters, but rather a complete, ready-to-use, executable cache implementation. 
Consequently, Evolve can automatically generate highly specialized caches tailored to a particular application domain, as well as more general-purpose cache implementations optimized across a broad and diverse set of workloads. 
We believe that this approach represents a promising step toward automating systems design and reducing the substantial manual effort traditionally required to develop high-performance caching libraries.

Evolve is designed to be highly generic and extensible, allowing it to adapt to evolving AI ecosystems and deployment requirements. 
In particular, the framework is largely independent of any specific language model and can readily integrate with a wide range of LLMs. 
Our current implementation supports multiple models out of the box, ranging from locally hosted open-source models to several tiers of commercially hosted models offered by different vendors.

Extending Evolve to support a new model requires only the implementation of a lightweight wrapper interface and the addition of the corresponding configuration entry. 
This modular design provides users with fine-grained control over the tradeoff between cost, performance, and model capabilities. 
It also ensures that Evolve can naturally benefit from future advances in language models and agentic systems without requiring changes to its core architecture. 

As discussed earlier, Evolve can be instantiated with an arbitrary pluggable collection of performance metrics together with user-defined priorities that determine how competing objectives are balanced during optimization. 
This extensible mechanism makes it straightforward to incorporate additional performance indicators as new optimization goals~emerge. 

Evolve also provides several mechanisms for controlling the behavior of the optimization process itself. 
Extension points enable regulating the scope of the search space, thereby balancing optimization cost and convergence speed against the degree of creative freedom afforded to the language model. 
Restricting modifications to a carefully selected set of extension points can focus exploration on promising regions of the design space and reduce resource consumption, while broader access allows the agent to investigate more radical architectural alternatives. 
Similarly, the gate framework provides fine-grained control over the validation process, enabling users to define the set of correctness, safety, and semantic checks that generated implementations must satisfy before they are admitted for simulation and evaluation.

We made several qualitative observations regarding the behavior of the hypothesis-generation agent. 
During many cycles, the agent proposed refinements not only for current champions but also for non-winning hypotheses and variants from previous iterations. 
This suggests that the agent was able to identify design directions that it considered promising even when their current instantiations did not achieve the best measured performance. Such behavior is particularly valuable because it encourages continued exploration of alternative regions of the design space and reduces the risk of prematurely converging to a local optimum. In doing so, the agent appeared capable of distinguishing between a weak implementation of an idea and a fundamentally unpromising design direction. 
Furthermore, the agent demonstrated substantial familiarity with the cache-management literature, including relatively recent developments. 
It frequently proposed modifications inspired by established caching techniques, combined ideas originating from different policies, and adapted them to the specific architecture under optimization. In several cases, it suggested novel extensions and hybridizations that went beyond the original formulations found in the literature. While not all such proposals ultimately proved beneficial, these observations highlight the potential of agentic optimization frameworks to leverage accumulated domain knowledge while simultaneously exploring previously untested combinations and design alternatives.

\subsection{Future Work}
\label{sec:future-work}

Despite its flexibility, Evolve currently has several limitations. 
At present, the framework supports only the Caffeine cache simulator~\cite{CaffeineProject} as its evaluation backend. 
While this choice provides a mature and high-performance simulation environment, broader support for alternative simulators would increase the framework's applicability. 
Integrating an additional simulator primarily requires implementing a wrapper that accepts cache implementations and workload traces as input and produces simulation results in Evolve's standardized format, along with a small number of framework-specific integration changes. 
We plan to generalize this component and add support for multiple simulators in future releases.

Another promising direction is to enrich the information available to the optimization process. Currently, Evolve reasons about workloads primarily through the empirical results produced during simulation. 
In the future, we plan to provide the framework with statistical characterizations of input traces, such as measures of temporal locality, recency-versus-frequency behavior, skewness, burstiness, and other workload features. 
Such information could help guide hypothesis generation and improve the efficiency of the search process. 
An alternative approach would be to expose entire traces directly to the language model for analysis.
However, given the potentially large size of real-world traces, this approach may incur substantial computational and monetary costs.

Finally, the current implementation of Evolve targets Rust as its sole implementation language. While Rust was chosen due to its performance, safety guarantees, and suitability for systems software, the framework's architecture is largely language-agnostic. 
Extending Evolve to support additional programming languages would primarily require adapting the prompting templates, implementing language-specific build and execution interfaces, and generalizing the gate infrastructure to accommodate different compilation and validation workflows. 
We view multi-language support as a natural extension of the framework.


After finishing running all the experiments reported here, we have asked the recently released Fable model to scan all "trails of thoughts" left by Evolve during these runs, and look for interesting inputs and anomalies.
Fable has discovered that during the last cycle of the Opus model that started from the S3-FIFO implementation, Evovle has discovered a clever way of hiding all the cache's metadata so that it will not be counted.
This highlights the utmost importance of having a detailed "trail of thought" such as the one left by Evolve, and of performing a post-mortem analysis of it.
The "misbehavior" we found in the above case suggests several interesting future research directions:
The obvious idea is to ask the agent that generates the invariants to provide a proof of correctness, e.g., using a formal verifier or a theorem prover.
However, the specific case we discovered here seems more like a loophole in the specification than a noncompliance in the generated hypothesis and respective variant's code.
Hence, there is a need for an effective automated way for additional agents to review the hypotheses and variants during the gating phase of Evolve, as well as at the end of each cycle, do help catch and filter out such abuses of loopholes.

\subsection{Final Thoughts}

Evolve implements the optimization loop with a deterministic orchestration surrounding a set of scoped agents, rather than simply instructing a single language model to carry out the entire flow as a sequence of steps.
We deliberately avoid the latter for several reasons. First, driving the whole cycle through a single agent is substantially more expensive: every step would accumulate into one ever-growing context, so the tokens consumed grow super-linearly as the conversation lengthens and prior phases are repeatedly re-read.
Second, a monolithic agentic flow is far less deterministic. Tasks that are naturally deterministic, such as compiling variants, running gates, computing fitness, ranking survivors, and appending to the ledger, are better expressed as ordinary code, where they are reproducible, auditable, and free of the variance inherent to language-model output.
Third, and most importantly, scoping each phase to its own agent is a form of context management. By giving the propose, build, and insight agents only the minimal context each task requires, every agent is focused on a singular task and therefore performs it more reliably.

We note that the domain of caching optimizations seems to be well suited for agentic frameworks like Evolve:
First, caching has well established precise performance metrics.
Second, the search space is large, but still constrained.
Third, it is relatively easy to verify basic caching functionality.
Fourth, there is vast literature on this topic, which was evidently incorporated in training data plus potentially RAG based data available to the models.
We speculate that platforms like Evolve can be relatively easily adapted to optimizing any domain that possesses these properties.

As a final comment, we note that Evolve also supports a semi-automated workflow that combines automated exploration with human expertise. 
In this mode, Evolve is allowed to execute several refinement cycles and generate a collection of candidate designs together with the insights it has accumulated. 
A human expert can then review the explored alternatives, analyze the generated results, and incorporate domain knowledge that may not be readily accessible to the automated process. 
Based on these observations, the expert may construct a new baseline design that synthesizes the most promising ideas uncovered so far, after which Evolve can resume its automated refinement loop. 
This human-in-the-loop approach leverages the complementary strengths of automated search and expert intuition, potentially leading to more effective designs than either approach could achieve independently.

\paragraph*{Acknowledgments:} We wish to thank Ben Manes, Gil Einziger, Stefan Schmid, and Ohad Eytan for many helpful discussions and insights, as well as to Roman Gershman for proposing to us to explore the DASH based cache architecture.

\bibliography{refs}

@article{Dash,
author = {Lu, Baotong and Hao, Xiangpeng and Wang, Tianzheng and Lo, Eric},
title = "{Dash: Scalable Hashing on Persistent Memory}",
year = {2020},
publisher = {VLDB Endowment},
volume = {13},
number = {8},
journal = {Proc. VLDB Endow.},
month = apr,
pages = {1147–1161},
}

@inproceedings{WLFU,
 author = {Karakostas, G. and Serpanos, D. N.},
 title = "{Exploitation of Different Types of Locality for Web Caches}",
 booktitle = {Proc. of the 7th Int. Symposium on Computers and Communications (ISCC)},
 year = {2002}
}

@article{CaffeineProject,
author={Ben Manes},
title = "{Caffeine: A High Performance Caching Library for Java 8}",
journal={https://github.com/ben-manes/caffeine},
year = 2026
}

@article{LIRS,
	author = {Jiang, Song and Zhang, Xiaodong},
	title = {LIRS: An Efficient Low Inter-reference Recency Set Replacement Policy to Improve Buffer Cache Performance},
	journal = {ACM SIGMETRICS},
    year  = 2002,
	pages = {31--42},
}

@book{LRU,
  author    = {John L. Hennessy and
               David A. Patterson},
  title     = "{Computer Architecture - A Quantitative Approach (5. ed.)}",
  publisher = {Morgan Kaufmann},
  year      = {2012}
}

@ARTICLE{HS89,
	author={M. D. {Hill} and A. J. {Smith}},
	journal={IEEE Transactions on Computers},
	title="{Evaluating Associativity in CPU Caches}",
	year={1989},
	volume={38},
	number={12},
	pages={1612-1630},
	month={Dec}
}

@inproceedings{AEF22,
author = {Adas, Dolev and Einziger, Gil and Friedman, Roy},
title = "{Limited Associativity Makes Concurrent Software Caches a Breeze}",
year = {2022},
booktitle = {Proceedings of the 23rd International Conference on Distributed Computing and Networking (ICDCN)},
pages = {87–96},
}

@inproceedings{BDFT23,
author = {Bender, Michael A. and Das, Rathish and Farach-Colton, Mart\'{\i}n and Tagliavini, Guido},
title = "{An Associativity Threshold Phenomenon in Set-Associative Caches}",
year = {2023},
booktitle = {Proceedings of the 35th ACM Symposium on Parallelism in Algorithms and Architectures (SPAA)},
pages = {117–127}
}

@TECHREPORT{GDSF,
    author = {Ludmila Cherkasova},
    title = {Improving WWW Proxies Performance with Greedy-Dual-Size-Frequency Caching Policy},
    institution = {In HP Tech. Report},
    year = {1998}
}

@inproceedings{GD,
 author = {Young, Neal},
 title = {On-line caching as cache size varies},
 booktitle = {Proc. of the second annual ACM-SIAM symposium on Discrete algorithms (SODA)},
 year = {1991},
 pages = {241--250}
}

@inproceedings{ARC,
 author = {Megiddo, Nimrod and Modha, Dharmendra S.},
 title = {ARC: A Self-Tuning, Low Overhead Replacement Cache},
 booktitle = {Proc. of the 2nd USENIX Conf. on File and Storage Technologies (FAST)},
 year = {2003},
 pages = {115--130}
}

@inproceedings{2Q,
 author = {Johnson, Theodore and Shasha, Dennis},
 title = {2Q: A Low Overhead High Performance Buffer Management Replacement Algorithm},
 booktitle = {Proc. of the 20th Int. Conf. on Very Large Data Bases (VLDB)},
 year = {1994},
 pages = {439--450},
}

@article{LRUK,
 author = {O'Neil, Elizabeth J. and O'Neil, Patrick E. and Weikum, Gerhard},
 title = {The LRU-K page replacement algorithm for database disk buffering},
 journal = {ACM SIGMOD Rec.},
 volume = {22},
 number = {2},
 month = jun,
 year = {1993},
 pages = {297--306}
}

@inproceedings{car,
 author = {Bansal, Sorav and Modha, Dharmendra S.},
 title = "{CAR: Clock with Adaptive Replacement}",
 booktitle = {Proc. of the 3rd USENIX Conference on File and Storage Technologies},
 series = {FAST},
 year = {2004},
 pages = {187--200}
}

@InProceedings{ALPS,
  author =	{Shahout, Rana and Friedman, Roy},
  title =	"{Sketching the Path to Efficiency: Lightweight Learned Cache Replacement}",
  booktitle =	{27th International Conference on Principles of Distributed Systems (OPODIS)},
  year =	{2024},
  volume =	{286},
  editor =	{Bessani, Alysson and D\'{e}fago, Xavier and Nakamura, Junya and Wada, Koichi and Yamauchi, Yukiko},
}

@article{wTinyLFU,
author = {Einziger, Gil and Friedman, Roy and Manes, Ben},
title = "{TinyLFU: A Highly Efficient Cache Admission Policy}",
year = {2017},
volume = {13},
number = {4},
journal = {ACM Trans. Storage},
month = nov,
articleno = {35},
}

@inproceedings{AdaptiveTinyLFU,
author = {Einziger, Gil and Eytan, Ohad and Friedman, Roy and Manes, Ben},
title = "{Adaptive Software Cache Management}",
year = {2018},
booktitle = {Proceedings of the 19th International Middleware Conference},
pages = {94–106},
numpages = {13},
series = {Middleware}
}

@article{LFRU,
  author       = {Muhammad Bilal and Shin{-}Gak Kang},
  title        = "{A Cache Management Scheme for Efficient Content Eviction and Replication in Cache Networks}",
  journal      = {{IEEE} Access},
  volume       = {5},
  pages        = {1692--1701},
  year         = {2017}
}

@inproceedings{DLIRS,
author = {Li, Cong},
title = "{DLIRS: Improving Low Inter-Reference Recency Set Cache Replacement Policy with Dynamics}",
year = {2018},
booktitle = {Proceedings of the 11th ACM International Systems and Storage Conference},
pages = {59–64},
series = {SYSTOR}
}

@inproceedings{Hyperbolic,
author = {Blankstein, Aaron and Sen, Siddhartha and Freedman, Michael J.},
title = "{Hyperbolic caching: flexible caching for web applications}",
year = {2017},
booktitle = {Proceedings of the 2017 USENIX Conference on Usenix Annual Technical Conference},
pages = {499–511},
series = {ATC}
}

@article{WebCacheSurvey,
author = {Podlipnig, Stefan and B\"{o}sz\"{o}rmenyi, Laszlo},
title = "{A Survey of Web Cache Replacement Strategies}",
year = {2003},
volume = {35},
number = {4},
journal = {ACM Comput. Surv.},
month = dec,
pages = {374–398}
}

@article{LFUDA,
author = {Arlitt, Martin and Friedrich, Rich and Jin, Tai},
title = "{Performance evaluation of Web proxy cache replacement policies}",
year = {2000},
publisher = {Elsevier Science Publishers B. V.},
volume = {39},
number = {1–4},
journal = {Perform. Eval.},
month = feb,
pages = {149–164}
}

@inproceedings{LeCaR,
author = {Vietri, Giuseppe and Rodriguez, Liana V. and Martinez, Wendy A. and Lyons, Steven and Liu, Jason and Rangaswami, Raju and Zhao, Ming and Narasimhan, Giri},
title = "{Driving Cache Replacement with ML-based LeCaR}",
year = {2018},
publisher = {USENIX Association},
booktitle = {Proceedings of the 10th USENIX Conference on Hot Topics in Storage and File Systems (HotStorage)}
}

@inproceedings{FRD,
	title="{FRD: A Filtering based Buffer Cache Algorithm that Considers both Frequency and Reuse Distance}",
    booktitle = {Proc. of the 33rd International Conference on Massive Storage Systems
and Technology (MSST)},
	author={Park, Sejin and Park, Chanik},
	year={2017}
}

@inproceedings {AdaptSize,
author = {Daniel S. Berger and Ramesh K. Sitaraman and Mor Harchol-Balter},
title = "{AdaptSize: Orchestrating the Hot Object Memory Cache in a Content Delivery Network}",
booktitle = {Proc of the 14th USENIX Symposium on Networked Systems Design and Implementation (NSDI)},
year = {2017},
pages = {483--498},
month = mar
}

@inproceedings {LRB,
author = {Zhenyu Song and Daniel S. Berger and Kai Li and Wyatt Lloyd},
title = "{Learning Relaxed Belady for Content Distribution Network Caching}",
booktitle = {Proc. of the 17th USENIX Symposium on Networked Systems Design and Implementation (NSDI)},
year = {2020},
pages = {529--544},
month = feb
}

@inproceedings {LHD,
author = {Nathan Beckmann and Haoxian Chen and Asaf Cidon},
title = "{LHD: Improving Cache Hit Rate by Maximizing Hit Density}",
booktitle = {Proc. of the 15th USENIX Symposium on Networked Systems Design and Implementation (NSDI)},
year = {2018},
pages = {389--403},
month = apr
}

@inproceedings {SIEVE,
author = {Yazhuo Zhang and Juncheng Yang and Yao Yue and Ymir Vigfusson and K.V. Rashmi},
title = "{SIEVE is Simpler than LRU: an Efficient Turn-Key Eviction Algorithm for Web Caches}",
booktitle = {Proc. of the 21st USENIX Symposium on Networked Systems Design and Implementation (NSDI)},
year = {2024},
pages = {1229--1246},
month = apr
}

@inproceedings{Baleen,
author = {Daniel Lin-Kit Wong and Hao Wu and Carson Molder and Sathya Gunasekar and Jimmy Lu and Snehal Khandkar and Abhinav Sharma and Daniel S. Berger and Nathan Beckmann and Gregory R. Ganger},
title = "{Baleen: ML Admission \& Prefetching for Flash Caches}",
booktitle = {Proc. of the 22nd USENIX Conference on File and Storage Technologies (FAST)},
year = {2024},
pages = {347--371},
month = feb
}

@inproceedings {GL-Cache,
author = {Juncheng Yang and Ziming Mao and Yao Yue and K. V. Rashmi},
title = "{GL-Cache: Group-Level Learning for Efficient and High-Performance Caching}",
booktitle = {Proc. of the 21st USENIX Conference on File and Storage Technologies (FAST)},
year = {2023},
pages = {115--134},
month = feb
}

@misc{MAT,
      title="{A Learned Cache Eviction Framework with Minimal Overhead}", 
      author={Dongsheng Yang and Daniel S. Berger and Kai Li and Wyatt Lloyd},
      year={2023},
      howpublished={arXiv \#2301.11886},
}

@inproceedings {OmniCache,
author = {Jian Zhang and Yujie Ren and Marie Nguyen and Changwoo Min and Sudarsun Kannan},
title = "{OmniCache: Collaborative Caching for Near-storage Accelerators}",
booktitle = {Proc. of the 22nd USENIX Conference on File and Storage Technologies (FAST)},
year = {2024},
pages = {35--50},
month = feb
}

@inproceedings{HR-Cache,
author = {Torabi, Hoda and Khazaei, Hamzeh and Litoiu, Marin},
title = "{A Learning-Based Caching Mechanism for Edge Content Delivery}",
year = {2024},
booktitle = {Proc. of the 15th ACM/SPEC International Conference on Performance Engineering (ICPE)},
pages = {236–246}
}

@inproceedings{SWE-agent,
author = {Yang, John and Jimenez, Carlos E. and Wettig, Alexander and Lieret, Kilian and Yao, Shunyu and Narasimhan, Karthik and Press, Ofir},
title = "{SWE-agent: Agent-Computer Interfaces Enable Automated Software Engineering}",
year = {2024},
booktitle = {Proc. of the 38th International Conference on Neural Information Processing Systems (NIPS)},
}

@inproceedings{Reflexion,
author = {Noah Shinn and Federico Cassano and Ashwin Gopinath and Karthik Narasimhan and Shunyu Yao},
title = "{Reflexion: language agents with verbal reinforcement learning}",
year = {2023},
booktitle = {Proc. of the 37th International Conference on Neural Information Processing Systems (NIPS)},
}

@misc{AlphaEvolve,
      title="{AlphaEvolve: A Coding Agent for Scientific and Algorithmic Discovery}", 
      author={Alexander Novikov and Ngân Vũ and Marvin Eisenberger and Emilien Dupont and Po-Sen Huang and Adam Zsolt Wagner and Sergey Shirobokov and Borislav Kozlovskii and Francisco J. R. Ruiz and Abbas Mehrabian and M. Pawan Kumar and Abigail See and Swarat Chaudhuri and George Holland and Alex Davies and Sebastian Nowozin and Pushmeet Kohli and Matej Balog},
      year={2025},
      howpublished={arXiv \#2506.13131}
}

@inproceedings{Cherrypick,
author = {Alipourfard, Omid and Liu, Hongqiang Harry and Chen, Jianshu and Venkataraman, Shivaram and Yu, Minlan and Zhang, Ming},
title = "{Cherrypick: adaptively unearthing the best cloud configurations for big data analytics}",
year = {2017},
publisher = {USENIX Association},
booktitle = "{Proc. of the 14th USENIX Conference on Networked Systems Design and Implementation (NSDI)}",
pages = {469–482}
}

@inproceedings{OtterTune,
author = {Van Aken, Dana and Pavlo, Andrew and Gordon, Geoffrey J. and Zhang, Bohan},
title = "{Automatic Database Management System Tuning Through Large-scale Machine Learning}",
year = {2017},
booktitle = {Proc. of the 2017 ACM International Conference on Management of Data (SIGMOD)},
pages = {1009–1024}
}

@inproceedings{S3FIFO,
author = {Yang, Juncheng and Zhang, Yazhuo and Qiu, Ziyue and Yue, Yao and Vinayak, Rashmi},
title = "{FIFO Queues Are All You Need for Cache Eviction}",
year = {2023},
booktitle = {Proc. of the 29th Symposium on Operating Systems Principles (SOSP)},
pages = {130–149}
}

@unpublished{GitHub,
    author = {Yaniv Holder},
    title = "{Evolve's Repository}",
    note = {\url{https://github.com/yanivholder2/cache-evolve}},
    year = 2026
}

@ARTICLE{Belady,
  author={Belady, L. A. and Palermo, F. P.},
  journal={IBM Journal of Research and Development}, 
  title="{On-line Measurement of Paging Behavior by the Multivalued MIN Algorithm}", 
  year={1974},
  volume={18},
  number={1},
  pages={2-19},
}

@inproceedings{HALP,
author = {Zhenyu Song and Kevin Chen and Nikhil Sarda and Deniz Alt{\i}nb{\"u}ken and Eugene Brevdo and Jimmy Coleman and Xiao Ju and Pawel Jurczyk and Richard Schooler and Ramki Gummadi},
title = "{HALP: Heuristic Aided Learned Preference Eviction Policy for YouTube Content Delivery Network}",
booktitle = {Proc. of the 20th USENIX Symposium on Networked Systems Design and Implementation (NSDI)},
year = {2023},
pages = {1149--1163},
month = apr
}
\bibliographystyle{ACM-Reference-Format}

\end{document}